\documentclass[twocolumn, twocolappendix]{aastex701}
\usepackage{silence}
\usepackage[version=4]{mhchem}
\usepackage{booktabs}
\usepackage{wrapfig}
\usepackage{tabularx,colortbl}
\usepackage{footnote}
\usepackage{threeparttablex, tablefootnote}
\usepackage{chemformula}
\usepackage{multirow}
\usepackage{overpic}
\usepackage{newunicodechar}
\usepackage{placeins}
\usepackage{csquotes}
\usepackage{amssymb}
\usepackage{pifont}
\usepackage{textcomp}
\usepackage{enumitem}
\usepackage{needspace}
\setkeys{Gin}{}
\usepackage{amssymb}  
\usepackage{amsmath}
\usepackage[left]{lineno}
\DeclareUnicodeCharacter{2713}{\checkmark}

\newcommand{\permil}{\textperthousand}


\newunicodechar{ }{\,}

\begin{document}

\title{Organic complexity in UV-irradiated \ce{CH3OH}:\ce{NH3} ice residues}
\author[0000-0001-8222-9586]{M. A. Maney}
\affiliation{Center for Astrophysics \textbar{} Harvard \& Smithsonian, 60 Garden St. Cambridge, MA 02138, USA}
\email{marissa.maney@cfa.harvard.edu}

\author{M. Rajappan}
\affiliation{Center for Astrophysics \textbar{} Harvard \& Smithsonian, 60 Garden St. Cambridge, MA 02138, USA}
\email{mrajappan@cfa.harvard.edu}

\author{N. Lotem}
\affiliation{Division of Geological and Planetary Sciences, California Institute of Technology, Pasadena, CA 91125, USA}
\email{nlotem@caltech.edu}

\author{J. M. Eiler}
\affiliation{Division of Geological and Planetary Sciences, California Institute of Technology, Pasadena, CA 91125, USA}
\email{eiler@caltech.edu}

\author{K. I. \"{O}berg}
\affiliation{Center for Astrophysics \textbar{} Harvard \& Smithsonian, 60 Garden St. Cambridge, MA 02138, USA} 
\email{koberg@cfa.harvard.edu}

\received{2026 March 4}
\revised{2026 November 3}
\accepted{2026 November 7}
\published{2026 December 24}

\begin{abstract}
Meteorites contain a vast array of organic molecules, some of which may have contributed to prebiotic chemistry on early Earth. One potential source of this molecular complexity is the energetic processing of interstellar and protostellar ices, where ultraviolet (UV) radiation gives rise to radicals, driving a rich organic ice chemistry. To investigate this organic production channel, we irradiate methanol–ammonia (\ce{CH3OH}:\ce{NH3}) ice analogs under astrophysically relevant conditions, including isotopically labeled mixtures to confirm carbon and nitrogen assignments. Following UV irradiation and thermal processing, refractory organic residues are recovered and analyzed using high-resolution Orbitrap mass spectrometry. The residues contain a diverse suite of organic products, including hexamethylenetetramine (HMT) and related compounds, and are enriched in nitrogen but depleted in oxygen relative to the starting ice composition (starting ice: C/O:H/C:N/C = 1.0:5.0:0.3; residue: 5.1:1.9:0.5). We identify seventeen molecular formulas consistent with amino acids, including formulas corresponding to fifteen of the twenty proteinogenic amino acids.  These include molecular formulas consistent with arginine, asparagine, and a \ce{C7} amino acid that, to our knowledge, have not previously been reported in astrophysical ice analog experiments, although structural isomers cannot be distinguished by the present analysis. Eleven of these overlap with formulas reported in samples from asteroid Bennu. These results demonstrate that UV processing of ammonia-rich interstellar ice analogs produces chemically diverse, nitrogen-rich organic residues containing numerous molecular formulas consistent with amino acids, supporting interstellar ice photochemistry as a source of prebiotically relevant organic material incorporated into primitive asteroids and meteorites.
\end{abstract}


\section{Introduction}
\label{sec:intro}

Interstellar icy grains contain and produce many of the complex organic molecules (COMs) that are seen during star and planet formation \citep{Tielens_1982,oberg_astrochemistry_2021}. The chemistry appears to be largely driven by energetically produced radicals, which form some COMs already in the cold clouds of gas and dust that precede Solar-type star formation, and then drives an expanded chemical complexity in the warmer stages that follow \citep{garrod_formation_2006,herbst_complex_2009,Bacmann_2012,Scibelli_2024}. Many of these interstellar organics likely survive the formation of a proto\-planetary disk, and in the case of the Solar System, there is evidence for their incorporation into primitive Solar System bodies like comets and asteroids \citep{altwegg_prebiotic_2016,Elsila_2012,Rubin_2019b,Oba_2019,naraoka_soluble_2023}. In the young Solar System, planetesimals seeded with interstellar organics may then have delivered key compounds, such as amino acids, to Earth through impacts \citep{Chyba_1990,Elsila_2009,
Goldman_2010,Anslow_2023}, linking interstellar chemistry to the pre\-biotic inventory of early Earth. The strength of this connection depends on how much of the organic composition of asteroids can be traced back to interstellar building blocks \citep{Alexander_2012}, given that asteroids, rather than the less altered comets, are thought to have dominated impacts on the young Earth \citep{Marty_2016}.

Among the asteroid fragments, carbonaceous chondrites are the most likely carriers of interstellar organics due to their relatively high organic content and moderately processed nature. Carbonaceous chondrites are lithified, sedimentary-like breccias assembled after early planetesimal formation from diverse precursor materials, including debris that experienced varying degrees of parent-body processing and differentiation, while retaining an overall chondritic bulk composition \citep{Scott_2003,Bischoff_2006}. Chondrites thus preserve a complex record of chemical evolution shaped by nebular and parent-body processing, with only a minor fraction of organic material likely retaining an unaltered interstellar origin \citep{Pizzarello_2006,Nittler_2016}. Carbonaceous chondrites and the recently returned samples from asteroids Ryugu and Bennu contain up to $\sim$5 wt\% carbon, much of which resides in the fine-grained matrix \citep{Alexander_2012,Alexander_2017,Yabuta_2023,Lauretta_2024}. Most of this carbon occurs as insoluble organic matter (IOM), a complex aromatic-rich macromolecular material containing aliphatic linkages and heteroatoms such as N, O, and S \citep{Cody_2002,Busemann_2006}. A smaller fraction of meteoritic organics exists as soluble organic matter (SOM), which is enriched in oxygen- and nitrogen-rich species such as amino acids \citep{Alexander_2017}.

Among the carbonaceous chondrites, highly altered meteorites such as CI chondrites contain the lowest amino acid abundances, while less altered CR chondrites show the highest levels \citep{Martins_2007,Glavin_2010,Burton_2012,GLAVIN_2018}. A similar trend is evident in recently returned asteroid samples. Bennu, which is less aqueously altered than Ryugu, contains a greater abundance and diversity of amino acids, including 14 proteinogenic amino acids, all five canonical nucleobases, and bio-essential sugars \citep{Oba_2019,Glavin_2025,McCoy_2025,furukawa_2025}, whereas Ryugu contains lower amino acid abundances and only a subset of nucleobases \citep{naraoka_soluble_2023,Parker_2023}. These compositional trends suggest that aqueous alteration on parent bodies reduces amino acid abundances, which may point to a more ancient, potentially interstellar origin for at least a portion of the chondritic amino acid inventory.

In addition to organic composition, isotopic signatures in meteoritic organics provide a second line of evidence for the contributions of interstellar chemistry \citep{Glavin_2010}. High levels of isotopic enrichment generally point to a cold (interstellar) origin, with Murchison and other CM meteorites exhibiting $\delta$D values of 300-3600\permil \, in some amino acids \citep{Engel_1990,Pizzarello_2005,Glavin_2010,GLAVIN_2018}. These isotopic anomalies are consistent with low temperature reactions in interstellar ices and partial inheritance from presolar environments \citep{Pizzarello_2006}. These high levels of isotopic enrichment do not, however, by themselves distinguish between scenarios in which detected amino acids and other complex organics were inherited directly from the interstellar medium (ISM) and those in which only simpler precursor species originated in the ISM, with subsequent parent-body aqueous alteration and thermal processing modifying amino acid abundances and compositions \citep{Glavin_2010,Burton_2012,Elsila_2012,Zeichner_2023_aa}. Achieving a better understanding of the origin of meteoritic complex organics in general, and amino acids in particular, therefore requires investigation of the molecular compositions and isotopic enrichments produced through interstellar and circumstellar ice chemistry.

Previous laboratory experiments have demonstrated that UV and electron irradiation of diverse interstellar ice analogs, including methanol-, ammonia-, and cyanide-bearing mixtures, readily produces a broad range of COMs, including amino acids \citep{bernstein_racemic_2002,munoz_caro_amino_2002,elsila_mechanisms_2007,Nuevo_2008,Danger_2013}, amphiphiles \citep{Dworkin_2001}, polyols \citep{Zhu_2020}, and nucleobases \citep{Oba_2019}. Product yields depend on factors such as ice composition, temperature, and photon fluence \citep{MunozCaro_2003,Nuevo_2008,materese_ice_2014,Javelle_2024}. The relative contributions of amines and cyanides to amino acid formation, the amino acid compositions expected from different interstellar ice analogs, and the relative efficiency of ice photochemistry versus parent-body processing in generating amino acids all remain largely open questions.

Motivated by these unknowns, we have developed a laboratory setup to investigate the formation of amino acids and other COMs of astrobiological interest under simulated interstellar, circumstellar, and protostellar ice conditions. The experimental setup and procedures, including ice deposition, irradiation, and sample transfer, are detailed in Section~\ref{sec:exp_details}. Section~\ref{sec:results} presents ex situ analyses of the organic residues using high-resolution mass spectrometry. The implications of these results for interstellar ice chemistry, amino acid formation pathways, and their relationship to meteoritic and asteroidal organic matter are discussed in Section~\ref{sec:discussion}, with conclusions and future directions summarized in Section~\ref{sec:conclusion}.


\section{Experimental Details} \label{sec:exp_details}

SPACEMOUSE (Surface Processing Apparatus for Chemical Exploration of Meteoritic Organics Under Simulated Environments) is a custom-built ultra-high vacuum (UHV) system designed to simulate interstellar ice organic chemistry under controlled conditions. The system enables the production, transfer, and storage of organic residues under vacuum, followed by their recovery and packaging under a high-purity \ce{N2}-backfilled atmosphere, thereby minimizing exposure to ambient laboratory conditions. In this work, interstellar ice analogs composed of \ce{CH3OH} and \ce{NH3} are deposited, subjected to ultraviolet irradiation, and warmed to produce refractory organic residues. These residues are subsequently characterized ex situ using Orbitrap mass spectrometry. The experimental setup, ice irradiation and residue formation procedures, and mass spectrometry methods are described in detail in the following subsections.

\subsection{Experimental Setup} \label{sec:exp_setup}

\begin{figure*}[t]
\centering
\includegraphics[width=\textwidth]{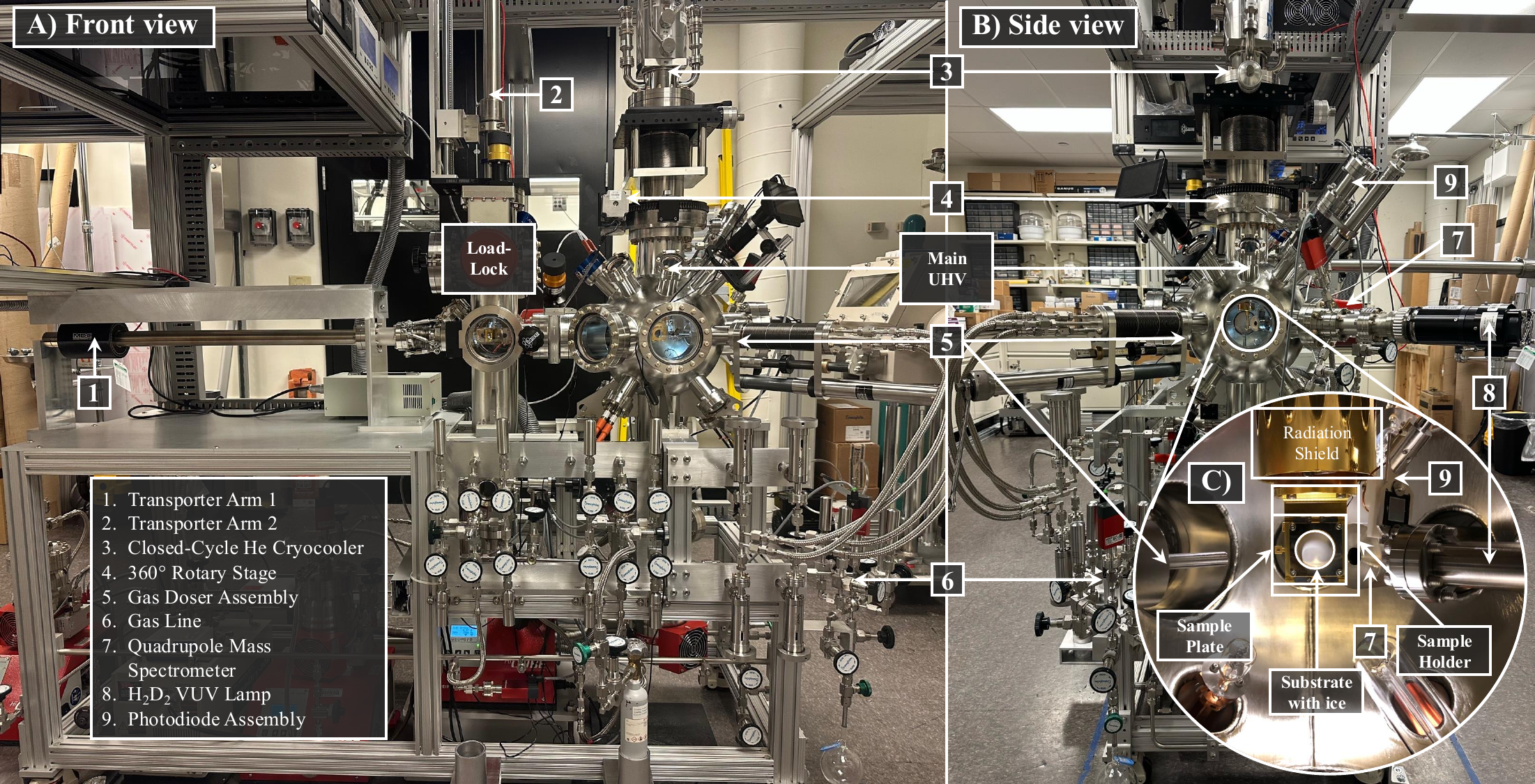}
\caption{Front (A) and side (B) photos of the SPACEMOUSE ultra-high vacuum (UHV) experimental setup. Major components of the system, including the main UHV chamber, load-lock chamber, cryostat, rotary stage, doser, quadrupole mass spectrometer (QMS), UV lamp, photodiode assembly, and transporter arms, are indicated. (C) Interior view of the main UHV chamber through the viewport, showing the cryogenic sample assembly, including the radiation shield, sample holder, removable sample plate, and substrate.}
\label{fig:spacemouse}
\end{figure*}

Experiments were conducted using the SPACEMOUSE laboratory setup at the Center for Astrophysics \textbar\ Harvard \& Smithsonian (Figure~\ref{fig:spacemouse}). The setup consists of a 12-inch outer diameter (OD) stainless steel spherical ultra-high vacuum (UHV) chamber evacuated by a turbomolecular pump (Pfeiffer Vacuum, HiCube 300) to a base pressure of $\mathrm{10^{-9}}$~mbar at room temperature and $\mathrm{10^{-10}}$~mbar at 8~K.

A closed-cycle He cryocooler (Advanced Research Systems, Inc., DE-204SE) is mounted on a differentially pumped 6-inch rotary stage, enabling 360\textdegree{} rotation of the sample. A gold-plated OFHC copper sample holder is held at the center of the main UHV chamber at the tip of the cryocooler extension. A radiation shield is thermally anchored to the first stage of the cryocooler to reduce the radiative heat load on the sample holder.

The drawer-style sample holder accommodates a removable, flag-style, gold-coated OFHC copper sample plate designed to interface with a magnetically coupled transporter arm for vacuum transfer. Spring-loaded ruby spheres provide reproducible mechanical positioning and ensure a well-coupled interface between the sample plate and holder, facilitating efficient thermal contact. A removable, 2~mm-thick, 25.4~mm-diameter quartz substrate (Crystran Ltd.), onto which the ice samples are deposited and irradiated, is clamped to the sample plate using a thin stainless-steel retaining plate and four M2 screws.

The cryocooler provides cooling to a base temperature of 8~K, while a resistive heater and temperature controller (Lake Shore Model 336) regulate the sample holder temperature between 8 and 300~K. Temperature is measured using calibrated silicon diode sensors mounted on the sample holder rather than the removable sample plate. The resulting thermal coupling between the sample holder and sample plate allows the sample holder temperature to serve as a proxy for the sample plate temperature. To determine the accuracy of the recorded temperatures, we performed a series of TPD experiments and compared the desorption peak temperatures with those obtained using a separate setup in which the temperature sensor was mounted directly on the sample plate. Peak desorption temperatures differed by less than 5~K between the two systems (Appendix~\ref{sec:appendixA_temp_calibration}). A quadrupole mass spectrometer (QMS; Pfeiffer Vacuum, QMG 250 PrismaPro, 1–300 u) with a small aperture provides a direct line-of-sight to the substrate, preferentially sampling gas-phase molecules desorbing from the substrate while minimizing contributions from the chamber background. Gaseous species released during temperature-programmed desorption (TPD) experiments are monitored using this QMS.
 
Once cooled to the desired temperature, vapors are directed toward the substrate using a custom gas doser assembly connected to a gas line (pressure $< 5 \times 10^{-4}$ mbar) equipped with leak valves and pressure sensors, where they condense to form the ice. During ice growth, the substrate is simultaneously exposed to vacuum ultraviolet (VUV) radiation. A \ce{H2D2} VUV light source (Hamamatsu L11798) irradiates the growing ice through an \ce{MgF2} window, producing radiation from 115–400~nm with dominant emission near 160~nm and a weaker contribution at 121~nm. The emission spectrum overlaps with absorption bands relevant to methanol and ammonia photochemistry (Appendix~\ref{sec:appendixB_UV_lamp_emission}). The photon flux is monitored using a retractable photodiode (Opto Diode, AXUV100G) that is periodically inserted into the beam path for flux measurements and retracted during experiments.

After irradiation and TPD experiments, the sample plate is transferred from the main UHV chamber to a load-lock chamber under vacuum using a magnetically coupled transporter arm equipped with a pincer grip. The load-lock chamber is isolated from the main chamber by a UHV gate valve and evacuated using an independent turbomolecular pumping station (Pfeiffer Vacuum, HiCube 80 Eco). A second transporter arm mounted on the load-lock chamber positions a parking station for multiple sample plates at the retrieval port, allowing samples to be recovered and packaged under a high-purity \ce{N2}-backfilled atmosphere while minimizing exposure to ambient air and moisture.

\subsection{Gas Mixture Preparation and Ice Deposition} \label{sec:gas_mix_prep_ice_dose}

Methanol (\ce{CH3OH}, HPLC grade, $\geq$ 99.99\%, Sigma-Aldrich) and ammonia (\ce{NH3}, anhydrous, $\geq$ 99.98\%, Sigma-Aldrich) were used for the unlabeled experiments. Isotopically labeled methanol ($\mathrm{^{13}CH_3OH}$, 99 atom \% $^{13}$C, Sigma-Aldrich) and ammonia ($\mathrm{^{15}NH_3}$, 98 atom \% $^{15}$N, Sigma-Aldrich) were used for the labeling experiments. Methanol-ammonia mixtures were prepared in the evacuated gas line by first introducing \ce{CH3OH} vapor from a dedicated glass bulb to a partial pressure of 16.6~mbar, followed by \ce{NH3} from a compressed gas canister until the total pressure reached 25~mbar. The gases were then allowed to mix within the gas line for 5~minutes prior to dosing with a target mixing ratio of \ce{CH3OH}:\ce{NH3} = 2:1.

The gas-phase composition of the \ce{CH3OH}:\ce{NH3} ice mixture was determined from ten independent co-deposition runs (June 2024--February 2025) to be \ce{CH3OH}:\ce{NH3} $\approx$ 3.0 $\pm$ 0.3, corresponding to mole fractions $x_{\mathrm{CH_3OH}} = 0.75 \pm 0.02$ and $x_{\mathrm{NH_3}} = 0.25 \pm 0.02$. These values were derived from QMS signal ratios of the dominant mass fragments ($m/z = 31$ for \ce{CH3OH}, $m/z = 17$ for \ce{NH3}), pre-calibrated using pure \ce{CH3OH} and \ce{NH3} gases at room temperature under identical electron-multiplier settings. The resulting mixture compositions are reported in Table~\ref{tab:Experiments}, and this gas-phase composition was taken to be representative of the deposited ice composition. Previous experiments have shown that in similar low-temperature regimes, using different molecular species (e.g., CO, N$_2$, O$_2$, CH$_4$, CO$_2$) \citep{Bisschop_2006,Fuchs_2006,He_2016}, sticking coefficients consistently approach unity when the surface temperature is well below the species' desorption temperature, supporting the near-unity assumption adopted here for \ce{CH3OH} and \ce{NH3}.

\newcommand{\iso}[2]{\makebox[1.5ex][r]{\textsuperscript{#1}}#2}

\begin{deluxetable*}{lcccccccc}[]
    \tablecolumns{9}
    \tablecaption{Experimental parameters for SPACEMOUSE UV irradiation of \ce{CH3OH}:\ce{NH3} ices.}
    \label{tab:Experiments}
    \tablehead{
        \colhead{\shortstack[c]{Exp.\\ID}} &
        \colhead{\shortstack[c]{Ice\\Composition\tablenotemark{a}}} &
        \colhead{\shortstack[c]{Temp\\(K)}} &
        \colhead{\shortstack[c]{$\Delta P_{\rm gas\,line}$\tablenotemark{b}\\(mbar)}} &
        \colhead{\shortstack[c]{Time\\(h)}} &
        \colhead{\shortstack[c]{UV Flux\\($\mathrm{photons\ cm^{-2}\ s^{-1}}$)}} &
        \colhead{\shortstack[c]{UV Photon Dose\\($\mathrm{photons~molecule^{-1}}$)}} &
        \colhead{\shortstack[c]{Thickness\tablenotemark{c}\\(ML)}} &
        \colhead{\shortstack[c]{Ice Ratio\tablenotemark{d}\\\ce{CH3OH}:\ce{NH3}}}
    }
    \startdata
    S1      & $\mathrm{\iso{}CH_3OH}$,        $\mathrm{\iso{}NH_3}$         & 50 & 3.7 & 46  & $\mathrm{1.4 \times 10^{14}}$  & 17 & 1400 & 3.0  \\  
    S2      & $\mathrm{\iso{}CH_3OH}$,        $\mathrm{\iso{}NH_3}$         & 75 & 3.7 & 46  & $\mathrm{1.6 \times 10^{14}}$  & 19 & 1400 & 3.3  \\
    S3      & $\mathrm{\iso{}CH_3OH}$,        $\mathrm{\iso{}NH_3}$         & 75 & 6.1 & 92  & $\mathrm{1.7 \times 10^{14}}$  & 23 & 2300 & 3.2  \\ 
    S4      & $\mathrm{\iso{}CH_3OH}$,        $\mathrm{\iso{15}NH_3}$       & 75 & 9.0 & 92  & $\mathrm{1.5 \times 10^{14}}$  & 15 & 3400 & 3.0  \\ 
    S5      & $\mathrm{\iso{13}CH_3OH}$,      $\mathrm{\iso{15}NH_3}$       & 75 & 8.6 & 92  & $\mathrm{1.5 \times 10^{14}}$  & 15 & 3300 & 2.9 \\ 
    S6      & $\mathrm{\iso{}CH_3OH}$,        $\mathrm{\iso{}NH_3}$         & 75 & 5.9 & 92  & $\mathrm{1.6 \times 10^{14}}$  & 23 & 2300 & 3.1  \\ 
    SB1\tablenotemark{e}     & $\mathrm{\iso{}CH_3OH}$,        $\mathrm{\iso{}NH_3}$         & 50 & 4.1 & 46  & 0   & 0 & 1600 & 3.3  \\
    SB2\tablenotemark{e}     & $\mathrm{\iso{}CH_3OH}$,        $\mathrm{\iso{15}NH_3}$       & 75 & 4.0 & 92  & 0   & 0 & 1500 & 2.6  \\
    \hline
    \enddata 

    \tablenotetext{a}{All \ce{CH3OH} and \ce{NH3} ices were prepared with $^{12}$C and $^{14}$N unless otherwise noted.}
    
    \tablenotetext{b}{$\mathrm{\Delta P_{\rm gas\,line}}$ denotes the pressure drop in the gas line during deposition and is used as an estimate of the total amount of deposited material.}

    \tablenotetext{c}{Approximate total deposited ice thickness in monolayers (ML), derived from  the pressure drop in the gas line during deposition.}

    \tablenotetext{d}{The Ice Ratio column gives the approximate deposited \ce{CH3OH}:\ce{NH3} ice ratio derived from QMS-calibrated room-temperature gas measurements.}

    \tablenotetext{e}{Blank experiments (SB1 and SB2) were prepared and processed identically to the irradiation experiments but were not exposed to UV photons.}
    
\end{deluxetable*}  

The total number of deposited molecules was estimated from the measured gas-line pressure depletion using the ideal gas law,
\begin{equation}
\mathrm{N_{mol}} 
=\mathrm{\frac{N_A \, \Delta P_{\mathrm{gas\,line}} \, V }{R \, T}}
\end{equation}
$\mathrm{N_A}$ is Avogadro's constant, $\mathrm{R}$ is the gas constant, $\mathrm{T}$ is the gas temperature, $\mathrm{\Delta P_{\mathrm{gas\ line}}}$ is the gas line pressure drop, and $\mathrm{V}$ is the calibrated gas line volume ($\mathrm{V \approx 64~\mathrm{cm^3}}$) which was determined by pressure expansion measurements. Assuming unity sticking coefficients, the resulting molecular column density was calculated assuming uniform coverage of the irradiated area and converted to monolayers using $1~\mathrm{ML} \approx 10^{15}~\mathrm{molecules~cm^{-2}}$. The ice deposition area ($\approx4.05~\mathrm{cm^{2}}$) was determined by photographing the deposited ice, outlining its boundary, and comparing this area to the known substrate area. For the experimental durations used here (46--92~h), the resulting ice thicknesses are $\sim1.4$--$3.4\times10^{3}$ monolayers ($\approx0.9$--$2.2~\mu\mathrm{m}$). These values are calculated, not assumed, from ice deposition rates of 0.3--0.6~ML~$\mathrm{min^{-1}}$, under the assumptions of a constant deposition rate throughout each run and that all gas depleted from the gas line is condensed onto the substrate.

\setcounter{footnote}{0}

As an independent estimate, following \citet{Acharyya_2007,Bisschop_2006}\footnote{These studies use the Langmuir approximation, where $1.33\times10^{-6}$ mbar\,s$^{-1}$ ($10^{-6}$ Torr\,s$^{-1}$ = 1~Langmuir (L)) corresponds to $\sim10^{15}$ molecules cm$^{-2}$. Here, we instead calculate molecular impingement rates directly from kinetic gas theory.}, we also calculated molecular impingement rates using kinetic gas theory (Langmuir approximation),

\begin{equation}
\mathrm{Z_i = \frac{P_i N_{\mathrm{A}}}{\sqrt{2\pi M_i R T}} = \frac{3.513 \times 10^{22} \, P_i}{\sqrt{M_i \, T}}},
\end{equation}

where $\mathrm{Z_i}$ is the impingement rate of species $\mathrm{i}$ in molecules cm$^{-2}$ s$^{-1}$, $\mathrm{P_i}$ is the partial pressure (Torr), $\mathrm{M_i}$ is the molar mass (g $\mathrm{mol^{-1}}$), $\mathrm{T}$ is the gas temperature (K), $\mathrm{N_{A}}$ is Avogadro's number, and $\mathrm{R}$ is the ideal gas constant. Partial pressures for \ce{CH3OH} and \ce{NH3} were estimated from the total chamber pressure rise at room temperature and QMS-derived ion intensities. The individual impingement rates were summed to obtain the total molecular flux. Assuming unity sticking coefficients and adopting $10^{15}$ molecules $\mathrm{cm^{-2}}$ as one monolayer, the corresponding deposition rate was calculated to $\sim0.6 \pm0.1~\mathrm{ML~min^{-1}}$ across the experiments, resulting in ice thickness estimates that agree with those derived from gas-line depletion measurements to within a factor of $\sim$2. Given the uncertainties associated with pressure measurements, QMS calibration, sticking coefficient assumptions, and the conversion between molecular flux and monolayer coverage, we consider these estimates to be consistent. The gas-line depletion method was adopted as the primary estimate of ice thickness throughout this work.

\subsection{Ice Irradiation and Residue Formation} \label{sec:ice_residue_methods}

During each experiment, the substrate was cooled to either 50 or 75~K and positioned at 45$^\circ$ relative to both the gas doser and the VUV light source, enabling simultaneous deposition and irradiation for 46—92 hours. The incident UV flux was monitored with a calibrated photodiode and was typically $2 \times 10^{14}$~photons~cm$^{-2}$~s$^{-1}$. The deposition and irradiation geometries are aligned such that the deposited and irradiated regions overlapped and were approximately identical in size. This was verified by depositing thick ice films to characterize the deposition footprint and by using a scintillator to map the UV beam profile.

The photon-per-molecule dose is defined as the total number of incident UV photons divided by the total number of molecules deposited on the substrate and is calculated as

\begin{equation}
\frac{\mathrm{Photons}}{\mathrm{Molecule}} 
= \mathrm{\frac{\Phi t \cos\mathrm{\theta} \, A}{N_{mol}}}
\end{equation}

\noindent where $\mathrm{\Phi}$ denotes the photon flux (photons cm$^{-2}$ s$^{-1}$), $\mathrm{t}$ is the irradiation time, $\mathrm{A \approx 4.05~cm^2}$ is the irradiated area, $\mathrm{N_{mol}}$ is the total number of deposited molecules as calculated above. The product $\mathrm{\Phi \, t}$ corresponds to the photon fluence (photons cm$^{-2}$).

Following concurrent deposition and irradiation, the sample was heated to 300~K at 2~K~min$^{-1}$ while monitoring desorbing species by QMS. The remaining refractory residue was retrieved by transferring the sample plate under vacuum to the load-lock chamber. A glove bag was attached to a quick-access door with a rubber O-ring, evacuated, and refilled with \ce{N2} three times. The load-lock chamber was then opened, and the sample plates were removed from the parking station. Inside the glove bag, the plates were disassembled, and the substrates were sealed under a nitrogen atmosphere in gold Mylar foil pouches using a mini impulse heat sealer for storage and transport for subsequent Orbitrap mass spectrometry analysis.

\subsection{Orbitrap Mass Spectrometry Methods} \label{subsec:orbitrap_methods}

Residues were transported to Caltech for Orbitrap mass spectrometric analysis and stored there at $-23\,^{\circ}\mathrm{C}$ until extraction. Extraction vials and glassware were combusted at 400~$\mathrm{^{\circ}C}$ prior to use and subsequently rinsed with high-purity water, methanol, dichloromethane, and hexane to minimize organic contamination. The experiments discussed here employed anaerobic extraction conditions, which were carried out in an oxygen-controlled glove box (\ce{O2} $\sim$ 30~ppm) to minimize oxidation. 

Residues were extracted using 1~mL of ultrapure Millipore water and then manually agitated for 5--10~minutes. The resulting aqueous extract was divided into two aliquots containing 0.45~mL of dissolved residue solution each. To each aliquot, 0.45~mL of HPLC-grade methanol was added, resulting in a final solvent composition of 50:50 (v/v) \ce{H2O}:\ce{CH3OH}. One aliquot was then acidified with 2~$\mathrm{\mu}$~L of formic acid (FA: \ce{HCOOH}). This promoted protonation and enhanced the detection of weakly ionizing compounds during positive-mode electrospray ionization. 

All mass spectrometric analyses were performed on a Thermo Scientific Q Exactive HF Orbitrap mass spectrometer equipped with an Ion Max API electrospray ionization source operated in positive-ion mode (ESI(+); resolving power 120{,}000 at $m/z$~200, increasing at lower masses as $\sqrt{200/(m/z)}$). Samples were introduced by direct infusion using a digitally controlled syringe pump, following previously reported ESI-Orbitrap methods \citep{Mueller_2022,Csernica_2023}. Prior to each analytical session, the mass spectrometer was tuned and externally calibrated using Pierce\texttrademark\ LTQ Velos ESI Positive Ion Calibration Solution. Following data acquisition, mass accuracy was further refined using internal sample-derived reference peaks; the resulting calibration was independently verified using amino acid standards analyzed during a subsequent visit to Caltech in September 2025, as described in Appendix~\ref{sec:appendixC_Orbitrap_mass_calibration}.

Isotopic labeling experiments with $\mathrm{^{13}CH_3OH}$ and $\mathrm{^{15}NH_3}$ were used to confirm incorporation of ice-derived carbon and nitrogen into the observed products through the expected mass shifts. These labeled experiments provided an important check on sample provenance and helped distinguish products formed during irradiation from potential background contaminants.

Orbitrap intensities are reported in normalized level (NL) units, arbitrary units proportional to the measured image-current amplitude and internally scaled by instrument acquisition settings. NL values can be used to compare the relative detectability of the same or closely related features measured under comparable acquisition conditions but should not be interpreted as absolute molecular abundances, as they depend on ionization efficiency, ion transmission, matrix effects, and detector response \citep{Eiler_2017}. As discussed in Section~\ref{subsec:elemental-composition}, NL values can still be used in aggregate to obtain semi-quantitative assessments of the overall residue composition. Science and blank peaks were considered coincident if their measured masses agreed within $\pm3$~ppm.  We only considered peaks with $\mathrm{NL_{science}/NL_{blank} > 100}$ to ensure that analyzed peaks are not due to contamination or solvent artifacts; the resulting peaks are all well above instrumental variability and consistent with Orbitrap detection limits for low-concentration analytes.

A conservative mass tolerance of $\pm5$ppm was adopted, consistent with previous high-resolution Orbitrap and astrochemical ice studies \citep{Makarov_2000,Eiler_2017,Danger_2013}. Detected science peaks lying 5–10~ppm from the theoretical mass were retained but classified as tentative. Molecular formulas were assigned by enumerating combinations of C, H, N, and O consistent with each detected neutral mass and retaining candidates whose theoretical $[\mathrm{M+H}]^{+}$ or $[\mathrm{M+Na}]^{+}$ masses agreed with the calibrated $m/z$ within $\pm5$ppm. Theoretical masses were calculated using IUPAC monoisotopic atomic masses and proton and sodium-ion masses of 1.00727646688 and 22.989218~Da, respectively. When multiple formulas satisfied the mass criterion, chemical plausibility constraints were applied, requiring $\mathrm{C \geq N}$, $\mathrm{C \geq O}$, and integer-valued double bond equivalents (DBEs) between 0 and 6. Further details of the formula assignment procedure are provided in Appendix~\ref{sec:appendixD_Orbitrap_formula_assignment}.

Using these assignments, we weighted the elemental counts of C, H, N, and O by the corresponding peak intensities to obtain intensity-weighted elemental ratios, e.g., $\mathrm{H/C} = \sum (I_i H_i) / \sum (I_i C_i)$, where $I_i$ is the measured signal intensity of each assigned peak.

\section{Results}\label{sec:results}

The experimental runs consisted of UV irradiation of \ce{CH3OH}:\ce{NH3} ice mixtures over a range of temperatures and irradiation durations, spanning photon-per-molecule doses of 15--23~photons~molecule$^{-1}$ (Table~\ref{tab:Experiments}). Following irradiation, the ices were heated in a TPD experiment. Comparison with non-irradiated control experiments revealed clear consumption of the starting ice constituents as well as the formation of new species desorbing across the full monitored temperature range up to room temperature. Qualitative TPD comparisons between non-irradiated and irradiated samples are provided in Appendix~\ref{sec:appendixE_TPDs}.

\begin{figure}[htb!]
    \centering
    \includegraphics[width=1.0\linewidth]{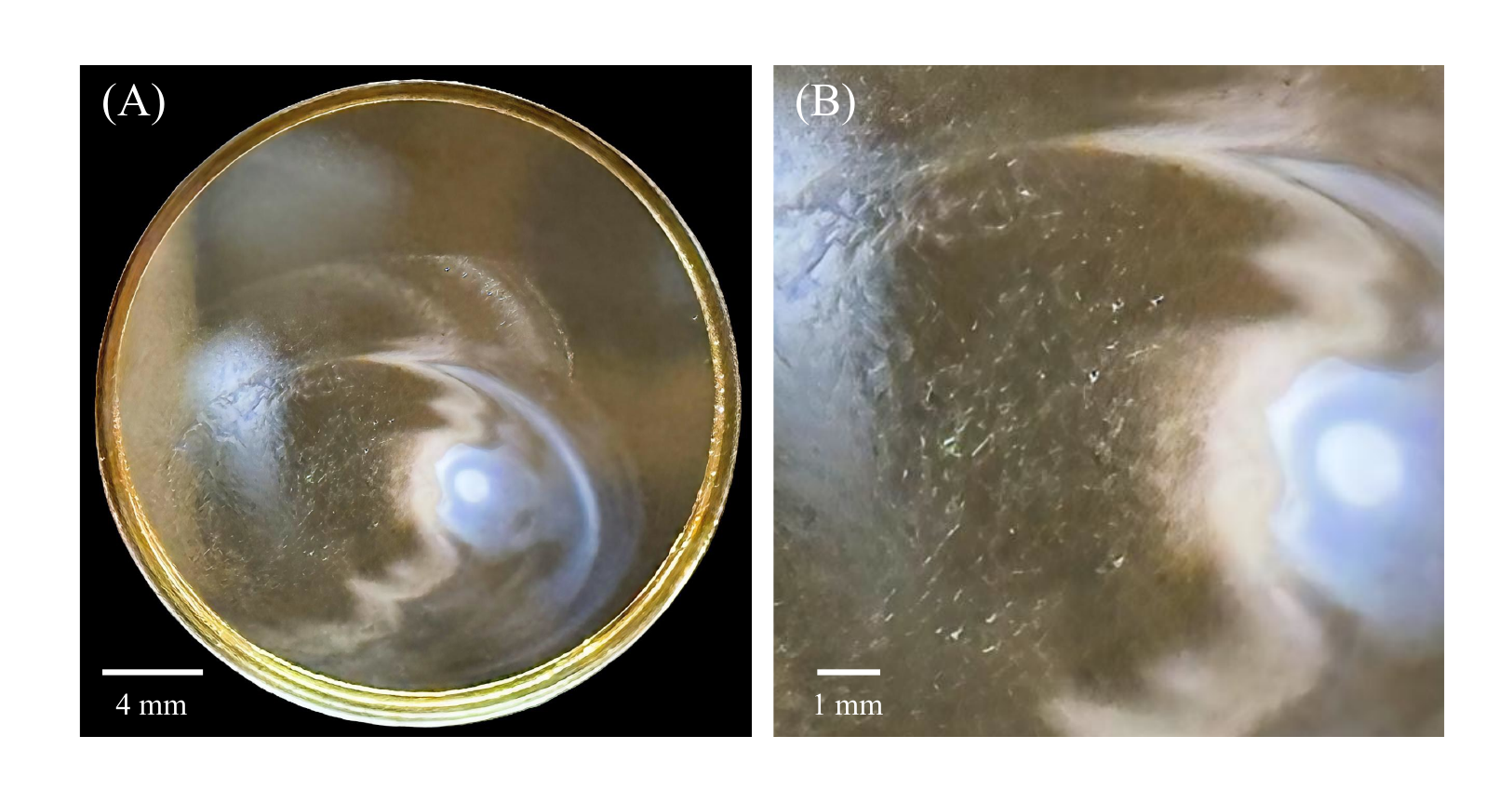}
    \caption{Representative residue formed from UV irradiation of \ce{CH3OH}:\ce{NH3} (2:1 gas mixture) ice on a quartz substrate. (A) Full substrate showing spatially nonuniform brown and red film concentrated near the center. (B) Zoomed view highlighting sub-mm crystalline features associated with the UV irradiation footprint.}
    \label{fig:residue}
\end{figure}

After thermal processing, sample retrieval and packaging, refractory residues were analyzed using high-resolution Orbitrap mass spectrometry. Visible refractory residues were reproducibly obtained following UV irradiation of \ce{CH3OH}:\ce{NH3} ices. Representative residue morphologies are shown in Figure~\ref{fig:residue}. The results are organized as follows. Section~\ref{subsec:formula-assignment} details the Orbitrap datasets, peak detection, and molecular formula assignments; Section~\ref{subsec:elemental-composition} presents the elemental ratios of the residues; and Section~\ref{subsec:amino-acid-consistent} describes molecular formulas consistent with amino acids.

\subsection{Orbitrap Data Molecular Formula Assignment}
\label{subsec:formula-assignment}

Identifying low-abundance organics in complex residues requires high-resolution tools such as Orbitrap mass spectrometry to resolve overlapping signals and enable confident assignment of molecular stoichiometries. We collected Orbitrap ESI(+) mass spectra ($m/z = 50$--300) at Caltech in October~2024 and March~2025 for dissolved residues (S1--S6), including both monoisotopic and isotopically labeled experiments, and non-irradiated blanks (SB1--SB2). Residue peaks were identified by comparison to the corresponding blanks, with detailed data processing and background removal procedures described in Appendix~\ref{sec:appendixG_Orbitrap_blanks}.

\setlength{\tabcolsep}{2.5pt}
\begin{deluxetable*}{lllccc}
\tablecolumns{6}
\tablecaption{Calibrated non-FA S3 baseline masses, isotopic shifts, and double bond equivalents (DBEs) for the 12 highest intensity CHN- and CHNO-bearing species detected in the unlabeled S3 residue.}
\label{tab:HMT_Analysis}
\tablehead{
\colhead{\shortstack[c]{Formula\\$\mathrm{M}$}} &
\colhead{\shortstack[c]{Plausible\\Assignment\tablenotemark{a}}} &
\colhead{\shortstack[c]{S3\\$m/z$ (ppm)\tablenotemark{b}}} &
\colhead{\shortstack[c]{$^{15}$N shift\\$\Delta m$ (S4--S3)\tablenotemark{c}}} &
\colhead{\shortstack[c]{$^{13}$C,$^{15}$N shift\\$\Delta m$ (S5--S3)\tablenotemark{c}}} &
\colhead{\shortstack[c]{DBE\\~}}
}
\startdata
\ce{C2H6N2}               & \nodata & 59.0604 (+0.99)  & 1.9940  & 4.0008  & 1 \\
\ce{C3H8N2}               & \nodata  & 73.0760 (-0.35)  & 1.9941  & 5.0041  & 1 \\
\ce{C4H9N3}               & \nodata  & 100.0869 (-0.31) & 2.9911  & 7.0045  & 2 \\
\ce{C5H8N2O}  & ethoxy-HMT derivative  & 113.0709 (-0.17) & 1.9940  & 7.0108  & 3 \\
\ce{C5H11N3}              & \nodata  & 114.1025 (-0.76) & 2.9911  & 8.0079  & 2 \\
\ce{C4H9N3O}              & \nodata  & 116.0818 (-0.55) & 2.9911  & 7.0045  & 2 \\
\ce{C5H11N3O}             & \nodata  & 130.0975 (+0.09) & 2.9909  & 8.0076  & 2 \\
\ce{C6H12N4}  & HMT  & 141.1133 (-1.24) & n.d.    & 10.0085 & 3 \\
\ce{C7H14N4}  & methyl-HMT  & 155.1290 (-0.67) & 3.9883  & 11.0117 & 3 \\
\ce{C7H14N4O} & methoxy-HMT & 171.1240 (-0.16) & contam. & 11.0119 & 3 \\
\ce{C8H16N4}  & ethyl-HMT  & 169.1449 (+0.69) & 3.9882  & 12.0149 & 3 \\
\ce{C8H16N4O} & ethoxy-HMT & 185.1399 (+1.03) & 3.9880  & 12.0148 & 3 \\
\enddata
\tablenotetext{a}{{
Assignments are based on compounds and derivatives reported in HMT-rich residues and related \ce{CH3OH}:\ce{NH3}:\ce{H2O} ice irradiation experiments \citep{Danger_2013, Olivares_2025} as well as in carbonaceous chondrites \citep{Oba_2020}.}}
\tablenotetext{b}{S3 $m/z$ values are reported with ppm errors in parentheses.}
\tablenotetext{c}{\textit{contam.} indicates a blank peak within $\pm$3 ppm at $\geq$1\% of the science intensity; \textit{n.d.} indicates no detection.}
\end{deluxetable*}

\begin{figure*}[htb!]
    \centering
    \includegraphics[width=1.0\textwidth]{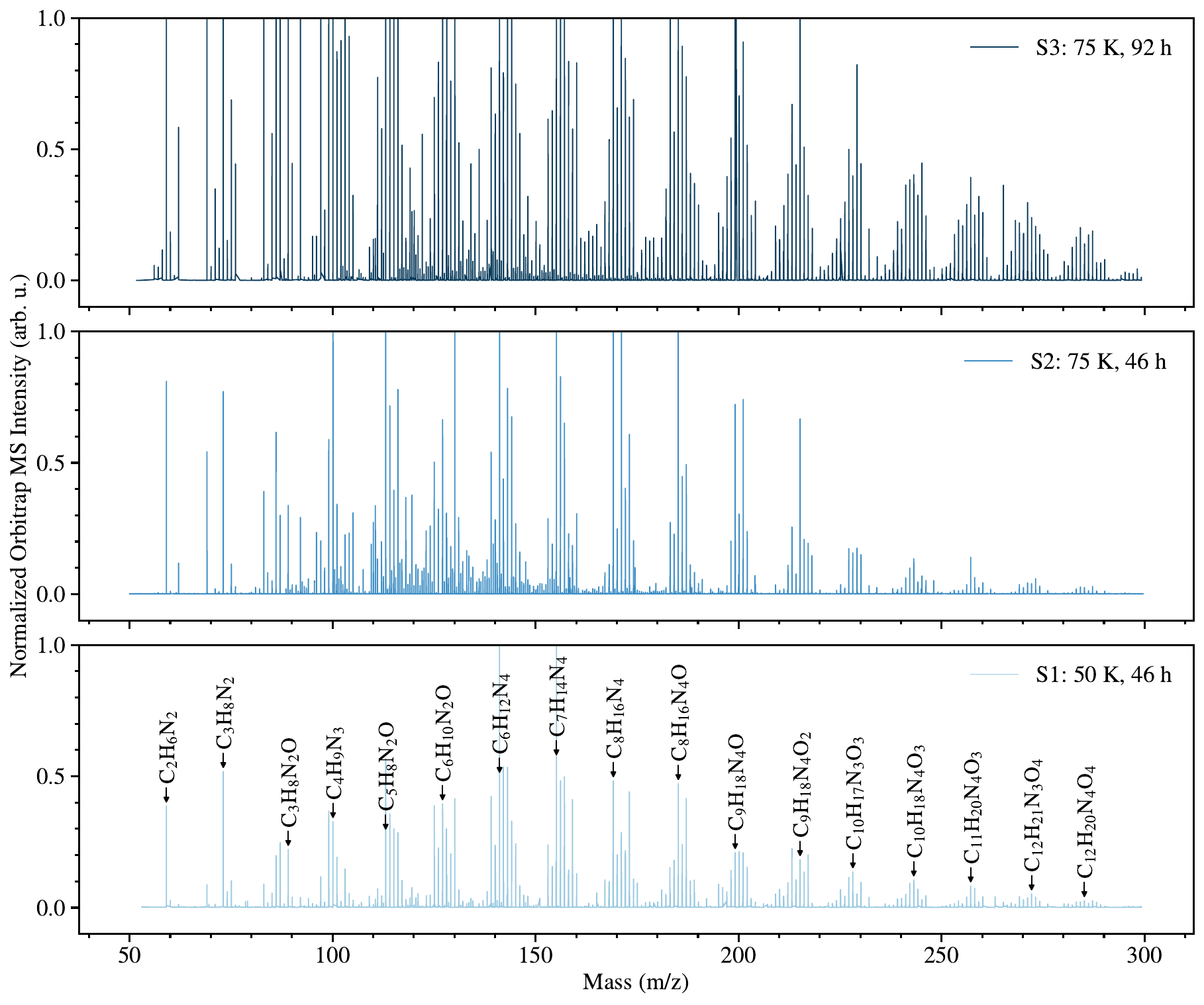} 
    \caption{Comparison of three residue solutions (S1, S2, and S3) analyzed by Orbitrap mass spectrometry following UV irradiation of \ce{CH3OH}:\ce{NH3} ices for 46~h at 50~K (S1), 46~h at 75~K (S2), and 92~h at 75~K (S3). In the bottom panel, detected CHN- and CHNO-bearing products are labeled.}
    \label{fig:Orbitrap_spectra}
\end{figure*}

Figure~\ref{fig:Orbitrap_spectra}  compares the Orbitrap mass spectra of residues S1–S3, with molecular formulas assigned to the most intense peaks. While Orbitrap high-resolution mass spectrometry tightly constrains elemental composition, it cannot distinguish constitutional isomers without tandem MS/MS, and individual molecular assignments are therefore not unique (i.e., multiple constitutional isomers can share the same elemental formula). First, HMT is a well-established product of UV irradiation experiments containing \ce{CH3OH} and \ce{NH3} \citep{bernstein_organic_1995,MunozCaro_2003,MunozCaro_2014,Danger_2013} and consistent with these studies, the patterns observed here suggest that HMT and its derivatives--particularly methyl-HMT--dominate the residue composition. Second, \ce{CH2} Kendrick mass defect analysis reveals distinct homologous series among the N-rich assignments, with successive members differing by \ce{CH2} while maintaining constant nitrogen and oxygen content and approximately constant Kendrick mass defect (Appendix~\ref{sec:appendixD_Orbitrap_formula_assignment}). Third, double bond equivalents support the prevalence of cyclic and/or unsaturated bonding, consistent with heterocyclic species such as HMT and its derivatives. Finally, these assignments are further supported by the expected mass shifts observed in the \ce{^{13}C}- and \ce{^{15}N}-labeled experiments (Table~\ref{tab:HMT_Analysis}; Appendix~\ref{sec:appendixF_Orbitrap_isotopic_shifts}; Figure~\ref{fig:orbitrap_isotopic_shifts_HMT}) together with the corresponding natural $M/M{+}1$ isotopic patterns in the unlabeled spectra, which increase systematically with carbon number.

Beyond the most strongly detected peaks, we quantified the number of peaks in the Orbitrap mass spectra for experiments S1–3 under both non-formic acid (FA) and FA analysis conditions, as described in Section~\ref{subsec:orbitrap_methods}. Following application of the detection and filtering criteria described there, the number of peaks, assigned molecular formulas, elemental-class distributions (CHO, CHN, CHNO) and elemental ratios for each analysis are summarized in Table~\ref{tab:formula_summary}. Across all six analyses, irradiated spectra over the 50–300 $m/z$ range contained 640--7,948 peaks, of which an average of $44.9 \pm 19.6$\% were assigned molecular formulas. CHNO formulas dominate the assigned molecular inventory across all analyses, accounting for 78.3–88.4\% of assignments, while CHO-only and CHN formulas account for 3.4–13.6\% and 6.9–11.8\%, respectively. Collectively, these assignments correspond to 1359 unique molecular formulas across all analyses. The substantially larger number of peaks in the S2 non-FA analysis is primarily attributable to a large population of low-intensity peaks near the detection threshold, resulting in a lower assignment fraction than in the other analyses.

\begin{figure}[htb!]
    \centering
    \includegraphics[width=0.45\textwidth]{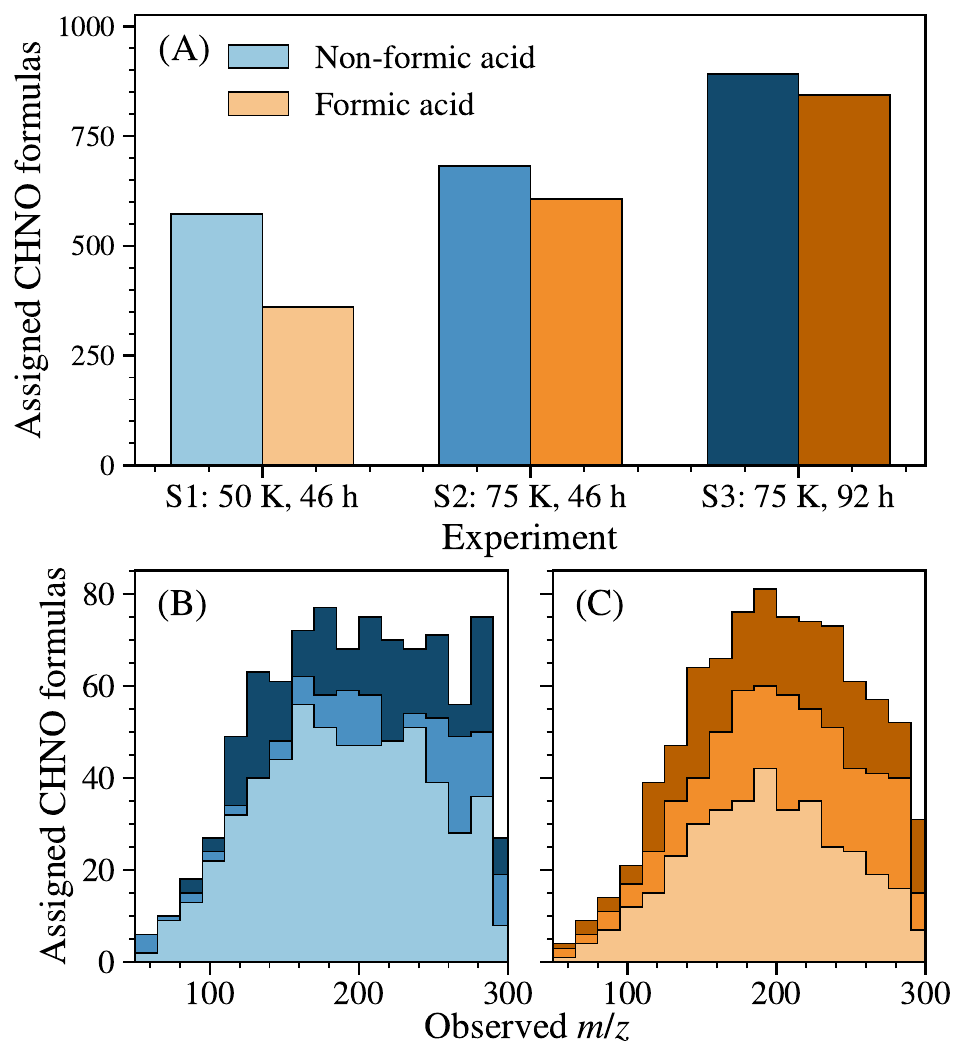}
    \caption{Assigned CHNO molecular formulas identified in experiments S1--S3 under non-formic acid (non-FA) and formic acid (FA) analysis conditions. (A) Total number of assigned CHNO molecular formulas for each experiment. (B,C) Histograms showing the distribution of assigned CHNO molecular formulas as a function of observed $m/z$ for the non-FA (left) and FA (right) analyses. Summary statistics for each experiment are provided in Table~\ref{tab:formula_summary}.}
        \label{fig:assigned_formulae_FA}
\end{figure}

Figure~\ref{fig:assigned_formulae_FA} shows that the warmer and longer-duration experiments recover larger inventories of assigned molecular formulas. Since the S1--S3 experiments also span increasing photon-per-molecule doses of 17, 19, and 23~photons~molecule$^{-1}$, respectively, the present experimental design does not isolate the individual effects of irradiation temperature, irradiation duration, and photon-per-molecule dose. The greater abundance of assigned molecular formulas in the 150–300~$m/z$ range for S2 relative to S1 in the non-FA analysis may indicate enhanced recovery of higher-mass molecular formulas at 75~K compared with 50~K. The S3 analyses recovered the largest molecular inventory under both non-FA and FA conditions, while the FA analysis of S3 recovered additional experiment-specific formulas across the 100--300~$m/z$ range, demonstrating that the non-FA and FA analyses provide complementary views of the molecular inventory. Representative non-FA S3 assignments are provided in Table~\ref{tab:sci_assignments}, with the complete dataset available in machine-readable format.

\newcommand{\FAclasshead}[1]{\noalign{\vskip2pt}\multicolumn{7}{c}{\textsc{#1}}\\\noalign{\vskip2pt}\tableline}
\newcommand{\formcount}[2]{%
  \makebox[2.2em][r]{#1}\,/\,\makebox[3.2em][l]{#2\%}%
}

\begin{deluxetable}{lcccccccccc}
\tablecaption{Summary of peaks over the 50–300 $m/z$ range, assigned molecular formulas by elemental class (CHO, CHN, and CHNO), and elemental ratios for the non-formic acid (non-FA) and formic acid (FA) analyses. Formula classes are reported as counts / percentages of total assigned formulas. Elemental ratios are reported as intensity-weighted values, with unweighted values in parentheses. Three additional CH-only formulas were identified in the non-FA S2 analysis. Experiments correspond to S1 (50 K, 46 h), S2 (75 K, 46 h), and S3 (75 K, 92 h).\label{tab:formula_summary}}

\tablehead{
\colhead{\begin{tabular}{c}Exp.\\ID\end{tabular}} &
\colhead{\begin{tabular}{c}Detected\\peaks\end{tabular}} &
\colhead{\begin{tabular}{c}Assigned\\peaks\end{tabular}} &
\colhead{\begin{tabular}{c}CHO\\formulas\end{tabular}} &
\colhead{\begin{tabular}{c}CHN\\formulas\end{tabular}} &
\colhead{\begin{tabular}{c}CHNO\\formulas\end{tabular}} &
\colhead{\raisebox{+0.1ex}{H/C}} &
\colhead{\raisebox{+0.1ex}{N/C}} &
\colhead{\raisebox{+0.1ex}{C/O}} &
\colhead{\raisebox{+0.1ex}{DBE}} 
}

\startdata
\FAclasshead{Non-formic acid}
S1 & 1195 & 573 &
\formcount{69}{12.0} &
\formcount{45}{7.9} &
\formcount{459}{80.1} &
1.9 (1.9) & 0.45 (0.34) & 4.9 (2.8) & 2.7 (2.6) \\
S2 & 7948 & 682 &
\formcount{93}{13.6} &
\formcount{52}{7.6} &
\formcount{534}{78.3} &
1.9 (1.8) & 0.48 (0.31) & 6.2 (2.9) & 2.8 (3.1) \\
S3 & 2334 & 892 &
\formcount{74}{8.3} &
\formcount{105}{11.8} &
\formcount{713}{79.9} &
2.0 (1.9) & 0.46 (0.35) & 5.6 (3.0) & 2.6 (2.7) \\
\hline
\FAclasshead{Formic acid}
S1 & 640 & 361 &
\formcount{17}{4.7} &
\formcount{25}{6.9} &
\formcount{319}{88.4} &
1.9 (1.8) & 0.45 (0.35) & 5.1 (2.9) & 2.8 (3.0) \\
S2 & 1010 & 607 &
\formcount{25}{4.1} &
\formcount{46}{7.6} &
\formcount{536}{88.3} &
1.9 (1.9) & 0.46 (0.36) & 4.7 (2.8) & 2.7 (2.8) \\
S3 & 1449 & 844 &
\formcount{29}{3.4} &
\formcount{87}{10.3} &
\formcount{728}{86.3} &
1.9 (1.9) & 0.44 (0.36) & 4.4 (3.0) & 2.7 (2.9) \\
\enddata
\end{deluxetable}

\subsection{Elemental Composition of Residues}
\label{subsec:elemental-composition}

We next used the assigned molecular formulas to examine the elemental composition of the dissolved residues. The resulting elemental ratios provide a bulk compositional description of the irradiated residues, analogous to elemental analyses of complex organic matter in meteorites and interstellar ices, but with several caveats. First, only a fraction of detected peaks were assigned molecular formulas due to the chemical complexity of the residues and the conservative assignment strategy; associated biases are discussed in Appendix~\ref{sec:appendixD_Orbitrap_formula_assignment}. Second, Orbitrap signal intensities cannot be interpreted as direct measures of molecular abundance because of compound-dependent ionization and matrix effects. Nevertheless, intensity-weighted elemental ratios provide an ensemble-level description in which molecular formulas contributing more strongly to the measured ion signal receive greater weight, an approach previously applied to complex organic mixtures analyzed by high-resolution mass spectrometry \citep{schmitt-kopplin_high_2010,Danger_2016}. We therefore report both intensity-weighted and unweighted elemental ratios, with the latter characterizing the assigned molecular-formula distribution independent of signal intensity.

\begin{figure}[htb!]
    \centering
    \includegraphics[width=0.45\textwidth]{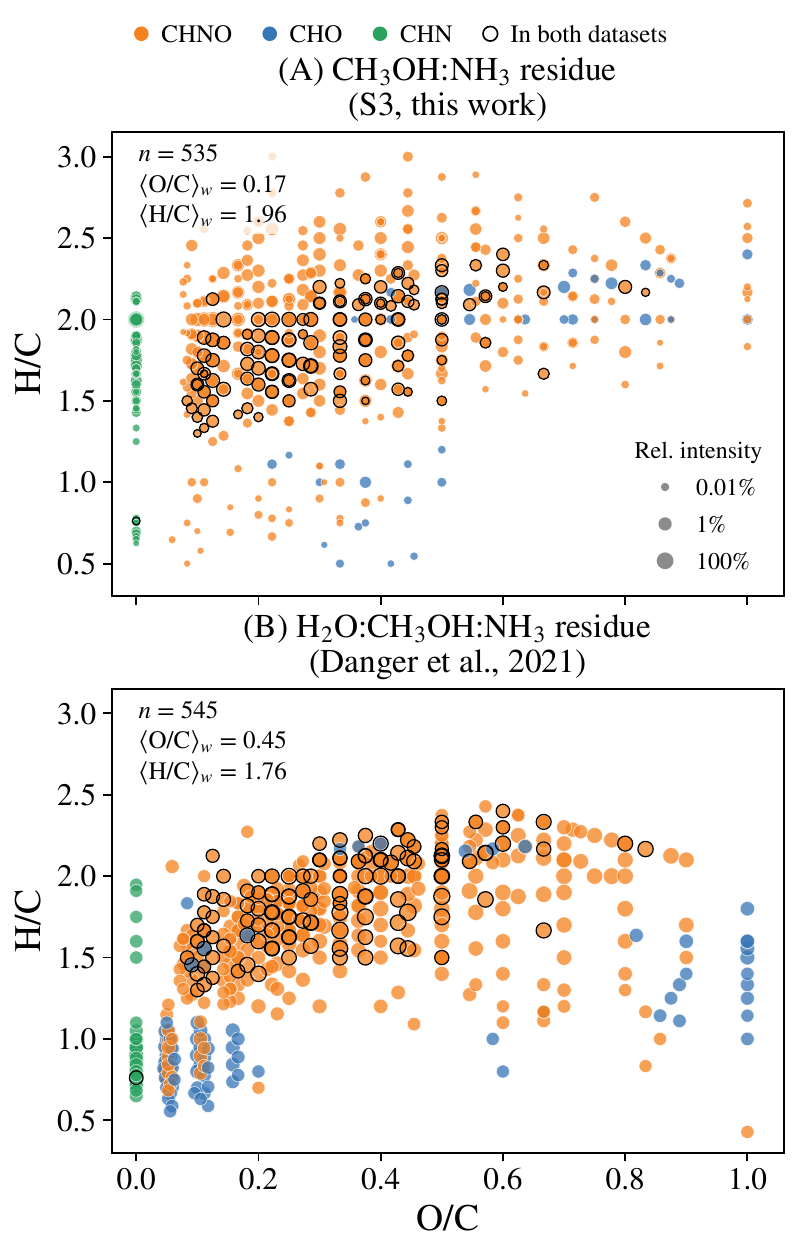}
    \caption{Van Krevelen comparison of ice residues produced in this work and by \citet{Danger_2021}.
    (A) \ce{CH3OH}:\ce{NH3} residue S3 (75~K, 92~h) and
    (B) \ce{H2O}:\ce{CH3OH}:\ce{NH3} pre-accretional residue, restricted to the common 147--300~Da mass range. For this comparison, S3 peaks were required to have S/N $\ge$ 3 and assignments were restricted to a 3~ppm mass tolerance and DBE = 0--20 (Appendix~\ref{sec:appendixD_Orbitrap_formula_assignment}). Formulas are classified as CHNO, CHO, or CHN. Black outlines indicate molecular formulas (C, H, N, and O composition) detected in both residues. Marker area scales logarithmically with ion intensity and is normalized independently within each dataset.
    Small, medium, and large marker sizes correspond approximately to intensities of
    $10^{3}$, $10^{5}$, and $10^{7}$ for S3, and $10^{4}$, $10^{6}$, and $10^{8}$
    for the \citet{Danger_2021} residue, respectively.}
    \label{fig:van_krevelen}
\end{figure}

Comparison of S3 with the \ce{H2O}:\ce{CH3OH}:\ce{NH3} pre-accretional residue of \citet{Danger_2021} reveals distinct coverage of Van Krevelen space (Figure~\ref{fig:van_krevelen}). Both residues are dominated by CHNO formulas, with 127 CHNO formulas shared between them, corresponding to 28\% of the CHNO formulas assigned in S3 and 30\% of those assigned in the \citet{Danger_2021} residue. Overall, the shared formulas are particularly prominent among the most intense assignments in S3, comprising 60\% of its 50 most intense formulas compared with only 12\% in the \citet{Danger_2021} residue. S3 also extends to higher H/C, reaching H/C = 3.0 with 34 formulas above H/C = 2.5, none of which have counterparts in the \ce{H2O}-containing residue, which instead contains a larger population of more unsaturated formulas (mean DBE 5.4 compared with 3.2 in S3, and 90 formulas with DBE $>$ 10 compared with 11). Only one CHN formula is shared between the residues (\ce{C21H16N2}, DBE = 15) and no CHO formulas are shared, and the distinct population of CHO formulas at low H/C and O/C in the \ce{H2O}-containing residue is essentially absent from S3, which contributes two formulas to that region against 52 in the \citet{Danger_2021} residue. This difference may reflect the influence of \ce{H2O} on ice photochemistry, including the production of reactive oxygen-bearing species and changes in radical trapping and recombination. However, differences in experimental conditions and ionization methods preclude attributing these compositional differences solely to the presence of \ce{H2O}.

Across the three residues (S1–S3), including both non-formic acid and formic acid analyses, the unweighted elemental ratios average H/C = $1.9 \pm 0.05$, C/O = $3.0 \pm 0.08$, and N/C = $0.34 \pm 0.02$, whereas the intensity-weighted ratios average H/C = $1.9 \pm 0.03$, C/O = $5.1 \pm 0.7$, and N/C = $0.46 \pm 0.01$.

\subsection{Molecular Formulas Consistent with Amino Acids}
\label{subsec:amino-acid-consistent}

We next use the assigned formulas to search for candidate CHNO-bearing amino acids previously reported in laboratory ice residues, carbonaceous meteorites, and asteroid samples \citep{cronin_amino_1983,Nuevo_2008,meinert_n_2012,Danger_2013,Glavin_2025}. As a control, we also screened for the sulfur-containing proteinogenic amino acids cysteine (\ce{C3H7NO2S}) and methionine (\ce{C5H11NO2S}), neither of which was detected in any residue. Representative non-FA S3 detection windows for the amino acid formulas searched in this study are shown in Appendix~\ref{sec:appendixH_Orbitrap_AA_panel}. Among the detected peaks, masses consistent with seventeen amino acid formulas were identified above the defined confidence thresholds, while four (phenylalanine, tryptophan, cysteine, and methionine) were not observed. The amino acid detection patterns across S1–S3, including adduct preference and extraction-dependent confidence levels, are summarized in Table~\ref{tab:AminoAcid_Detections_clean}.

\newcommand{\AAclasshead}[1]{\noalign{\vskip2pt}\multicolumn{5}{c}{\textsc{#1}}\\\noalign{\vskip2pt}\tableline}

\begin{deluxetable*}{llccc}
\tablecolumns{5}
\tablecaption{Molecular formulas consistent with amino acids in residues S1 (50 K, 46 h), S2 (75 K, 46 h), and S3 (75 K, 92 h), with additional detections in isotopically labeled experiments reported in Table~\ref{tab:AA_isoshifts_clean}}
\label{tab:AminoAcid_Detections_clean}
\tablehead{
\colhead{\shortstack[c]{Formula\\$[\mathrm{M}]$}} &
\colhead{\shortstack[c]{Plausible\\Assignment}} &
\colhead{\shortstack[c]{S1\tablenotemark{a,b}\\~}} &
\colhead{\shortstack[c]{S2\\~}} &
\colhead{\shortstack[c]{S3\\~}}
}
\startdata
\AAclasshead{Non-polar}
\ce{C2H5NO2}   & Glycine              & \textbf{d}/c              & -/\textbf{d}               & \textbf{d}/\textbf{d}\\
\ce{C3H7NO2}   & Alanine              & \textbf{d}/\textbf{d}     & \textbf{d}/\textbf{d}      & \textbf{d}/\textbf{d}\\
\ce{C4H9NO2}   & Aminoisobutyric Acid & \textbf{d}/\textbf{d}     & \textbf{d}/\textbf{d}      & \textbf{d}/\textbf{d}\\
\ce{C5H9NO2}   & Proline              & c/c                       & c/c                        & \textbf{d}/\textbf{d}\\
\ce{C5H11NO2}  & Valine               & c/c                       & c/c                        & \textbf{d}/c\\
\ce{C6H13NO2}  & Leucine              & c/c                       & c/c                        & c/\textit{d}\\
\ce{C7H15NO2}  & \ce{C7}--Amino Acid  & \textbf{d}/\textbf{d}     & \textbf{d}/\textbf{d}      & \textbf{d}/\textbf{d}\\
\hline
\AAclasshead{Polar}
\ce{C3H7NO3}   & Serine               & c/\textbf{d}              & c/\textbf{d}               & c/\textbf{d}\\
\ce{C4H9NO3}   & Threonine            & \textbf{d}/\textbf{d}     & \textbf{d}/\textbf{d}      & \textbf{d}/\textbf{d}\\
\ce{C4H8N2O3}  & Asparagine           & -/\textbf{d}              & \textit{d}/\textbf{d}      & \textbf{d}/\textbf{d}\\
\ce{C5H10N2O3} & Glutamine            & \textbf{d}/\textbf{d}     & \textbf{d}/\textbf{d}      & \textbf{d}/\textbf{d}\\
\ce{C9H11NO3}  & Tyrosine             & -/-                       & -/-                        & \textbf{d}/-\\
\hline
\AAclasshead{Acidic}
\ce{C4H7NO4}   & Aspartic Acid        & c/\textbf{d}              & \textit{c}/\textbf{d}      & c/\textbf{d}\\
\ce{C5H9NO4}   & Glutamic Acid        & -/\textbf{d}              & -/\textit{d}               & \textbf{d}/\textbf{d}\\
\hline
\AAclasshead{Basic}
\ce{C6H14N2O2} & Lysine               & c/-                       & c/-                        & \textbf{d}/\textbf{d}\\
\ce{C6H9N3O2}  & Histidine            & \textbf{d}/c              & \textbf{d}/\textit{d}      & \textbf{d}/\textit{d}\\
\ce{C6H14N4O2} & Arginine             & c/-                       & c/-                        & c/-\\
\enddata

\tablenotetext{a}{Entries are listed as [M+H]$^{+}$/[M+Na]$^{+}$.}
\tablenotetext{b}{Detection codes: \textbf{d} = detection in the non-FA analysis; \textit{d} = detection observed exclusively in the FA analysis; c = contamination; -- = not detected. Entries are listed as [M+H]$^{+}$/[M+Na]$^{+}$.}
\end{deluxetable*}

\begin{deluxetable*}{llllcc}
\tablecolumns{6}
\tablecaption{Calibrated non-FA S3 baseline masses and isotopic shifts for amino acid-consistent assignments detected in SPACEMOUSE residues.}
\label{tab:AA_isoshifts_clean}

\tablehead{
\colhead{\shortstack[c]{Formula\\$[\mathrm{M}]$}} &
\colhead{\shortstack[c]{Plausible\\Assignment}} &
\colhead{\shortstack[c]{Representative\\isomers\tablenotemark{a}}} &
\colhead{\shortstack[c]{S3\\$m/z$ (ppm)\tablenotemark{b}}} &
\colhead{\shortstack[c]{$^{15}$N shift\\$\Delta m$ (S4--S3)\tablenotemark{c}}} &
\colhead{\shortstack[c]{$^{13}$C,$^{15}$N shift\\$\Delta m$ (S5--3)\tablenotemark{c}}}}
\startdata
\ce{C2H5NO2}     &  Glycine                   & —                              & 76.0393 (+1.37) & n.d.   & 3.0037 \\
\ce{C3H7NO2}     &  Alanine                   & $\beta$-alanine                & 90.0550 (+0.05) & (0.9970) & 4.0071 \\
\ce{C3H7NO3}     &  Serine\tablenotemark{d}   & isoserine                      & 128.0318 (-0.49) & n.d.   & 4.0071 \\
\ce{C4H9NO2}     &  Aminoisobutyric Acid      & $\alpha$-/$\beta$/$\gamma$-ABA & 104.0706 (+0.64) & 0.9970 & 5.0105 \\
\ce{C4H9NO3}     &  Threonine                 & —                              & 120.0655 (-0.06) & contam.     & 5.0105 \\
\ce{C4H8N2O3}    &  Asparagine                & isoasparagine                  & 133.0608 (-0.74) & (1.9940) & (6.0075) \\
\ce{C5H9NO2}     & Proline                    & —                              & 116.0706 (-0.64) & 0.9970 & 6.0138 \\
\ce{C5H11NO2}    &  Valine                    & norvaline, isovaline           & 118.0863 (-0.94) & 0.9970 & 6.0138 \\
\ce{C6H13NO2}    &  Leucine\tablenotemark{d}  & norleucine, isoleucine         & 154.0838 (-0.05) & 0.9970 & 7.0172 \\
\ce{C4H7NO4}     &  Aspartic Acid             & —                              & 156.0267 (-0.53) & n.d.   & 5.0105 \\
\ce{C5H10N2O3}   & Glutamine                  & isoglutamine                   & 147.0764 (+0.09) & 1.9941 & 7.0109 \\
\ce{C6H14N2O2}   & Lysine                     & —                              & 147.1128 (+0.12) & 1.9941 & 8.0142 \\
\ce{C6H9N3O2}    &  Histidine                 & —                              & 156.0768 (+0.75) & n.d.   & contam. \\
\ce{C5H9NO4}     & Glutamic Acid              & —                              & 170.0424 (-0.33) & n.d.   & 6.0138 \\
\ce{C6H14N4O2}   & Arginine                   & —                              & contam.               & 3.9881   & (10.0082) \\
\ce{C9H11NO3}    & Tyrosine                   & —                              & 182.0812 (+1.41) & n.d.   & contam. \\
\ce{C7H15NO2}    & \ce{C7}--Amino Acid             & —                              & 146.1176 (-0.46) & 0.9970 & 8.0205 \\
\enddata

\tablenotetext{a}{Alternative assignments list meteoritically relevant amino acid isomers with the same elemental formula where applicable; formula assignments alone do not distinguish structural isomers.}

\tablenotetext{b}{S3 $m/z$ values are reported with ppm errors in parentheses.}

\tablenotetext{c}{Detection codes: contam. = contaminant peak within $\pm$3 ppm; n.d. = no detection. Values in parentheses denote tentative detections with $5 < |\Delta m| \leq 10$ ppm from the theoretical mass.}

\tablenotetext{d}{For serine and leucine, S3 was observed as the sodium adduct and S4/S5 as protonated adducts; isotopic shifts were computed using adduct-corrected neutral masses.}

\end{deluxetable*}

\begin{figure*}[htb!]
    \centering
    \includegraphics[width=1.0\textwidth]{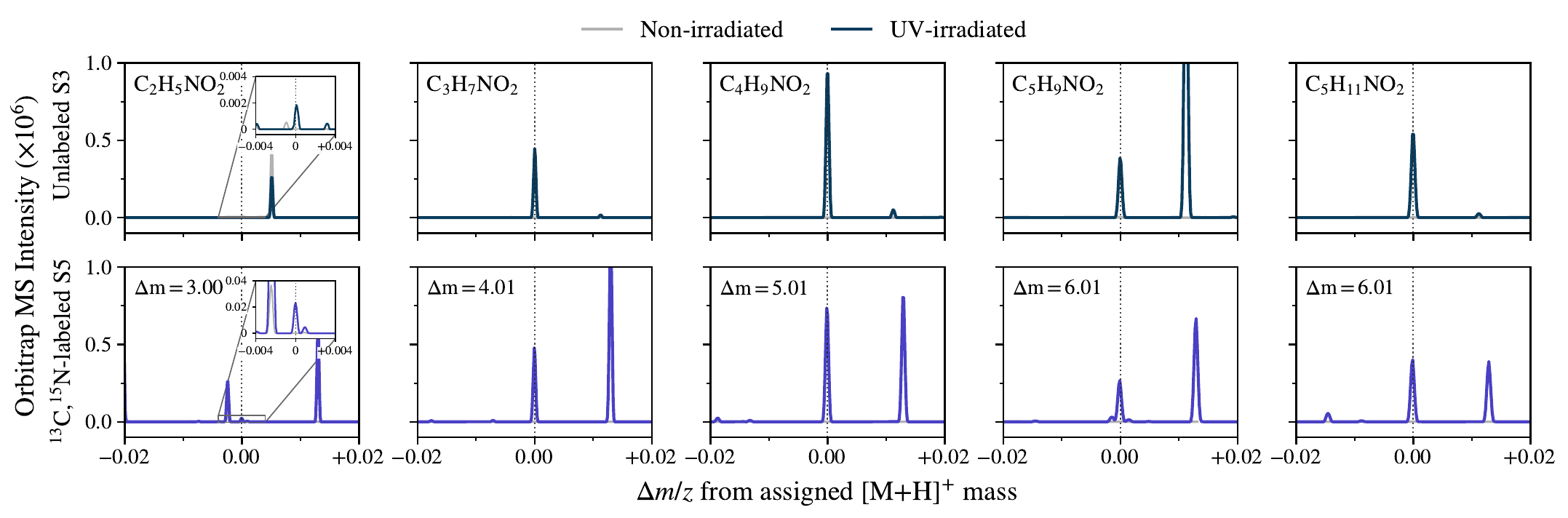} 
    \caption{\textbf{Top:} Calibrated Orbitrap ESI(+) mass spectra from the non-FA residue solution showing molecular formulas consistent with glycine, alanine, aminoisobutyric acid (AIB), proline, and valine in the residue produced from a \ce{CH3OH}:\ce{NH3} ice irradiated for 92~h at 75~K (S3), compared to a non-irradiated blank experiment (SB1). \textbf{Bottom:} Corresponding isotopically shifted detections in the non-FA residue solution produced from a \ce{^{13}CH3OH}:\ce{^{15}NH3} ice irradiated for 92~h at 75~K (S5), compared to a non-irradiated blank experiment (SB2). Spectra are plotted as $\Delta m/z$ relative to the assigned theoretical monoisotopic [M+H]$^{+}$ masses of the assigned formulas and normalized to the intensity of the assigned feature in each panel. Vertical dotted lines indicate the assigned [M+H]$^{+}$ masses ($\Delta m/z=0$). Insets provide an expanded view of the weaker glycine signal in both experiments.}
    \label{fig:amino_acids}
\end{figure*}

The top panel of Figure~\ref{fig:amino_acids} shows calibrated Orbitrap ESI(+) mass spectra containing peaks consistent with glycine, alanine, aminoisobutyric acid (AIB), proline, and valine in the unlabeled S3 residue, while the bottom panel shows the corresponding isotopically shifted detections in the \ce{^{13}C},\ce{^{15}N}-labeled S5 residue. Glycine and alanine represent relatively simple amino acids, AIB is a well-established marker of abiotic synthesis, and proline (cyclic) and valine (branched) are structurally more complex species. These five detections, together with most of the additional candidate amino acid formulas listed in Table~\ref{tab:AA_isoshifts_clean}, are also observed in the isotopically substituted experiments, demonstrating that they originate from the ice rather than laboratory contamination. Non-detections are likely due to a lower overall Orbitrap signal in the \ce{^{12}C},\ce{^{15}N}-labeled S4 residue (Appendix~\ref{sec:appendixF_Orbitrap_isotopic_shifts}). The weaker S4 signal may reflect run-to-run differences in sample concentration, ionization, ion transmission, or other instrumental factors and therefore likely reflects experimental or instrumental variability. We note that the doubly substituted experiment does not show a similar decrease in ion intensities, which suggests that \ce{^{15}N} substitution does not substantially alter the chemical reactivity.

Although molecular formulas consistent with amino acids are detected in this study, Orbitrap MS alone cannot uniquely determine atomic connectivity or distinguish among constitutional isomers. The assigned molecular formulas are also consistent with numerous other CHNO compounds, including alternative amino acid isomers (representative examples are listed in Table~\ref{tab:AA_isoshifts_clean}), amino alcohols, hydroxy acids, amides, and numerous other constitutional CHNO isomers. Consequently, these assignments should be interpreted as amino acid–consistent molecular formulas rather than definitive structural identifications. Confirmation will require targeted tandem mass spectrometry (MS/MS).

\begin{figure}[htb!]
    \centering
    \includegraphics[width=0.45\textwidth]{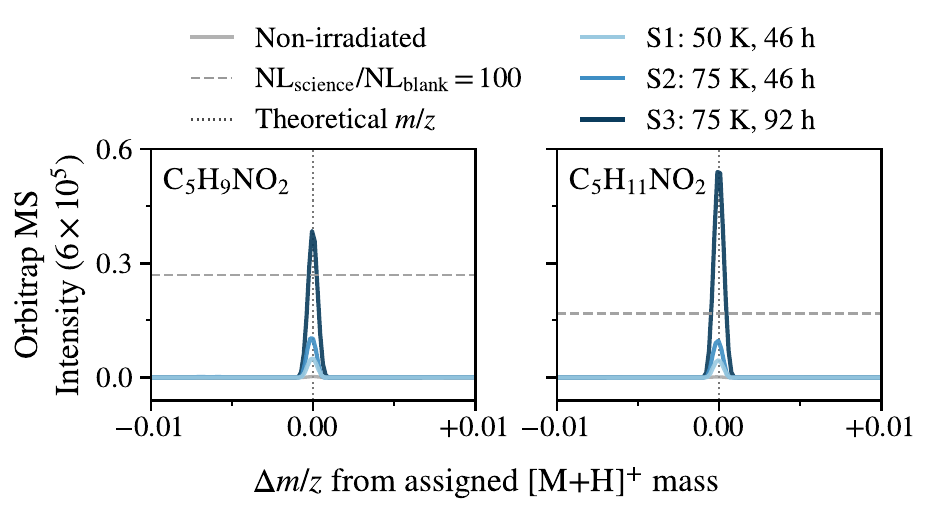} 
    \caption{Calibrated Orbitrap ESI(+) spectra for proline- and valine-consistent formulas in residues S1 (50~K, 46~h), S2 (75~K, 46~h), and S3 (75~K, 92~h) versus a non-irradiated blank (SB1), plotted relative to theoretical protonated masses and normalized to the S3 peak. The dashed line marks the confidence threshold ($\mathrm{NL_{science}/NL_{blank}}>100$), which only S3 exceeds, demonstrating greater detectability in the warmer, longer-duration, higher-dose experiment.}
    \label{fig:Alanine_detection}
\end{figure}

One feature of these experiments that supports the amino acid-consistent assignments is how their detectability depends on the sample preparation protocol. Masses consistent with non-polar amino acids (e.g., glycine, alanine, aminoisobutyric acid, proline, and valine) are consistently detected across experiments, predominantly as protonated species, and are largely insensitive to FA addition. In contrast, several polar and basic amino acids exhibit enhanced detectability in the presence of FA, although FA addition also increases the frequency of blank-adjacent features and therefore reduces the number of detections satisfying our confidence criteria. Molecular formulas consistent with polar oxygen-rich species such as serine and asparagine, as well as acidic amino acids (aspartic and glutamic acid), are frequently detected as sodiated adducts ([M+Na]$^+$). Masses consistent with basic amino acids, including lysine and histidine, preferentially form protonated species but show improved consistency in the runs with FA. These trends reflect systematic differences in ionization efficiency and cation coordination across amino acid classes (Table~\ref{tab:AminoAcid_Detections_clean}).  Consistent with the broader increase in assigned organic molecular formulas observed in the warmer and longer-duration irradiation experiments, we also observe a larger number of molecular formulas consistent with amino acids under these conditions. This trend is illustrated for proline- and valine-consistent formulas in Figure~\ref{fig:Alanine_detection}.

\section{Discussion}\label{sec:discussion}

\subsection{Residue Bulk Composition}\label{subsec:bulk_composition}

Bulk elemental compositions of ice-photochemistry residues, meteoritic organic matter, and asteroid samples provide a useful basis for comparison, allowing evaluation of whether they experienced similar photochemical or thermal processing histories. Although Orbitrap signal intensities (NL) reflect relative ionization responses rather than absolute concentrations, intensity-weighted elemental ratios can provide an approximate description of ensemble elemental composition in complex organic mixtures, while unweighted ratios characterize the distribution of assigned molecular formulas independent of signal intensity \citep{Danger_2016}. We therefore use intensity-weighted or unweighted H/C, N/C, and C/O ratios according to the metric reported in the comparison study, allowing the SPACEMOUSE and literature values to be compared on a consistent basis. Our simplified \ce{CH3OH}:\ce{NH3} ice mixture is not intended to reproduce the full complexity of astrophysical ices; accordingly, these comparisons are intended primarily as a proof-of-concept rather than as direct analogues of asteroid or meteoritic organic chemistry.

Although molecular formulas containing no oxygen comprise only approximately 8--12\% of the assigned molecular inventory, they account for approximately 37 $\pm$ 3.8\% of the total assigned Orbitrap ion intensity in ESI(+) mode. These formulas therefore contribute prominently to the positive-ion mass spectra. However, relative ESI(+) signal intensity should not be interpreted directly as relative molecular abundance because protonatable and basic compounds, including many nitrogen-containing species, can be preferentially ionized in positive mode.

Complementary ESI($-$) measurements were also performed, but no analyte peaks were detected above the background noise under the conditions used here. This lack of detection is unlikely to be solely due to insufficient residue abundance, as a macroscopic residue was visible following warm-up and numerous molecular formulas were readily detected above the background level from the same residue in ESI(+) mode. Interestingly, this behavior contrasts with \ce{H2O}-containing ice residues \citep{Danger_2016, Urso_2020}, for which substantial molecular distributions have been detected in ESI($-$), suggesting that the presence of \ce{H2O} in the initial ice may influence the composition of species efficiently detected in negative-ion mode. However, the lack of ESI($-$) detections cannot establish the absence of specific chemical classes, such as acids or alcohols, because the present measurements provide molecular-formula rather than structural assignments and are subject to polarity-dependent ionization efficiencies. Thus, the present measurements do not permit a quantitative comparison of the abundance of these N-rich species with acidic or otherwise poorly ionizing components of the residue.

The Orbitrap data also reveal nitrogen-rich formulas such as \ce{C2H6N2}, \ce{C3H4N2}, \ce{C3H8N2}, \ce{C4H9N3}, and \ce{C5H3N5}, consistent with small polyamines (R–\ce{NH2}), imines (C=NR), amidines (RC(=NR')N\ce{R2}), guanidine-type species (\ce{HNC(NH2)2}), and both conjugated and non-conjugated N-heterocycles (e.g., imidazole, pyridine, piperazine), among other isomeric CHN compounds that cannot be uniquely distinguished from formula alone. When considering the 12 highest intensity molecular formulas the average elemental ratio is: H/C~$\approx$~2.1, C/O~$\approx$~13, N/C~$\approx$~0.59, and double bond equivalent (DBE)~$\approx$~2.0. The elevated N/C ratio suggests that these molecular families may play an important role in sequestering nitrogen into stable, refractory organic frameworks, although their relative abundance cannot be inferred directly from ESI(+) ion intensities. 

Intensity-weighted elemental ratios across three residues (S1–3), under both non-formic acid (FA) and FA conditions, average H/C = 1.9, C/O = 5.1, and N/C = 0.46. Relative to the initial ice composition (H/C = 5.0, C/O = 1.0, and N/C = 0.3), these values indicate substantial dehydrogenation and oxygen loss while retaining a nitrogen-rich organic composition. Despite the absence of \ce{H2O} in the SPACEMOUSE experiments, similar elemental ratios have been reported for residues produced from \ce{H2O}:\ce{CH3OH}:\ce{NH3} ices, including H/C = 1.5, C/O = 2.5, and N/C = 0.4 derived using a different mass-spectrometric compositional approach \citep{Danger_2013}, and intensity-weighted values of H/C = 1.8, C/O = 5.0, and N/C = 0.4 \citep{Danger_2016}. Notably, broadly similar bulk elemental compositions are observed despite the limited molecular-formula overlap between S3 and the \ce{H2O}-containing pre-accretional residue of \citet{Danger_2021} discussed above.

\citet{Fresneau_2017} identified two distinct molecular distributions in VUV-processed \ce{H2O}:\ce{CH3OH}:\ce{NH3} ice residues: a carbon distribution with lower N/C ratios and a nitrogen-enriched distribution with substantially higher N/C ratios. The SPACEMOUSE elemental ratios are similar to those of their carbon distribution. We use the unweighted SPACEMOUSE ratios for this comparison because their molecular-formula distribution was not weighted by ion intensity. To follow their convention, we report O/C rather than C/O here. The six SPACEMOUSE analyses yield N/C = 0.34 and O/C = 0.34, compared with N/C = 0.34 and O/C = 0.35 for the carbon distribution of their 3:1:1 ice residue. Differences in mass range and formula-assignment criteria, particularly the N/C constraint applied here, which excludes part of the nitrogen-enriched compositional space identified in that study, limit the extent to which this similarity can be interpreted as evidence for similar overall residue compositions.

The similarity between the unweighted N/C and O/C ratios of the SPACEMOUSE residues and the carbon distribution of \citet{Fresneau_2017} is notable given the absence of \ce{H2O} in the SPACEMOUSE ices. Increasing \ce{H2O} enhanced nitrogen incorporation in their experiments, which they attributed to \ce{NH3} trapping and altered radical chemistry. The substantial nitrogen incorporation observed here shows that \ce{H2O} is not required to produce N-rich refractory organic material from \ce{CH3OH}:\ce{NH3} ices.

The soluble organic matter of carbonaceous meteorites and asteroids exhibits broadly similar elemental ratios despite their distinct parent-body histories. For example, both Murchison and asteroid Bennu display H/C = 1.6–2.5, C/O $\approx$ 5, and N/C = 0.03–0.04 \citep{schmitt-kopplin_high_2010,Glavin_2025}. The similarity in H/C and C/O ratios between the SPACEMOUSE residues and the SOM of Murchison and Bennu, together with the divergence in N/C
ratios, shows that similar bulk oxidation states can arise from distinct pathways, including ice photochemistry and parentbody alteration. Therefore, bulk oxidation metrics alone do not uniquely constrain formation history. This contrast indicates preferential nitrogen incorporation and retention relative to oxygen during UV processing, and suggests that bulk N/C ratios may provide a more diagnostic constraint on formation environment. Previous experiments have demonstrated substantial nitrogen depletion and molecular reorganization during aqueous alteration of ice-derived organic residues \citep{Danger_2021}. Future work should identify the pathways controlling the evolution of ice-generated molecular complexity during parent-body processing, including decomposition, polymerization/condensation, oxidation, and nitrogen loss. Experiments incorporating water-rich ices, different nitrogen sources, and mineral–organic interactions will help determine how these processes regulate the preservation and transformation of nitrogen-rich organic material.

\subsection{Amino Acid Formation Pathways in Ices}

Amino acids, the building blocks of proteins in biology, are central to origin-of-life scenarios \citep{Kitadai_2018} and have been detected in carbonaceous meteorites, cometary material, and samples returned from primitive asteroids \citep{Pizzarello_2006,Elsila_2009,Glavin_2025}. The molecular formulas detected here are consistent with a diverse amino acid inventory, although the present analysis cannot distinguish amino acids from other structural isomers. Unlike many previous laboratory ice irradiation studies \citep{bernstein_racemic_2002,munoz_caro_amino_2002}, the present work did not employ harsh acid hydrolysis during sample preparation. Consequently, the amino acid-consistent molecular formulas observed here cannot be attributed to post-extraction acid hydrolysis and instead reflect products formed during ice photochemistry and/or subsequent thermal warm-up. Based on previous experimental and theoretical work \citep{Woon_2002,bernstein_racemic_2002,munoz_caro_amino_2002,elsila_mechanisms_2007, Rimonla_2010,Rimola_2012}, icy amino acid production may proceed through at least three distinct chemical pathways:

\begin{enumerate}[label=\Roman*.]
    \item Strecker-like synthesis, in which an aldehyde (R--CHO) or ketone (R--CO--R') supplies the $\alpha$-carbon, \ce{NH3} provides the amine functionality, and HCN supplies the nitrile carbon, producing $\alpha$-aminonitrile intermediates that subsequently hydrolyze to amino acids, for example during ice warm-up or parent-body processing \citep{bernstein_racemic_2002,Bernstein_2004,Danger_2011b,Danger_2011a,Danger_2012}. 

    \item Other HCN-based mechanisms, in which HCN contributes both the nitrogen and $\alpha$-carbon, while additional carbon atoms are supplied by carbonyl species produced during \ce{CH3OH} photochemistry or, in some pathways, by HCN-derived fragments themselves \citep{Woon_2002,elsila_mechanisms_2007}.

    \item An HCN-free route in which the carbon backbone originates from alcohol- or carbonyl-derived photoproducts (commonly originating from \ce{CH3OH}), with nitrogen incorporated from \ce{NH3}, yielding amino acid precursors without the involvement of cyanide chemistry \citep{Sorrell_2001,Woon_2002,munoz_caro_amino_2002,elsila_mechanisms_2007}.
\end{enumerate}

These pathways may favor different amino acid distributions. HCN-based pathways (I/II) proceed through aminonitrile intermediates in which the amine (-\ce{NH2}) and carboxyl (-COOH) group are attached onto the same ($\alpha$) carbon, yielding $\alpha$-amino acids. Given the limited carbon inventory available in this \ce{CH3OH}:\ce{NH3} ice, these pathways are expected to result in small, straight-chain amino acids such as glycine and alanine \citep{bernstein_racemic_2002,elsila_mechanisms_2007}. In contrast, NH\textsubscript{3}-rich, HCN-free photochemistry (pathway III) is expected to proceed through direct radical recombination involving species produced from \ce{NH3} and \ce{CH3OH} (and other organics), enabling more flexible C--N bond formation and a broader amino acid inventory that includes branched, non-$\alpha$, acidic, and basic species \citep{munoz_caro_amino_2002,Nuevo_2008,meinert_n_2012,Danger_2013,Sugahara_2019}. 

We detect molecular formulas consistent with fifteen proteinogenic amino acids, including all acidic and basic species and several nitrogen-rich amino acids (e.g., arginine, glutamine, and asparagine), as well as a \ce{C7} amino acid. The assignments reported here are treated as amino acid-consistent molecular formulas rather than definitive structural identifications. No molecular formulas consistent with methionine, phenylalanine, cysteine, or tryptophan were detected, reflecting precursor limitations including the absence of sulfur-bearing species and the difficulty of forming aromatic structures during UV ice photochemistry \citep{munoz_caro_amino_2002,Nuevo_2008}. Several of these molecular formulas correspond to multiple amino acid constitutional isomers and therefore cannot be uniquely assigned to individual amino acids. For example, \ce{C6H13NO2} is consistent with both leucine and isoleucine, while \ce{C3H7NO2} is consistent with alanine, $\beta$-alanine, and sarcosine. This distinction is chemically important because chromatographically resolved analyses of related ice residues demonstrate that isomeric amino acids, including $\alpha$- and $\beta$-amino acids, can exhibit different distributions depending on processing conditions \citep{Garcia_2024}. The inability to distinguish structural isomers also limits interpretation of specific amino acid formation pathways, as discussed below. Unlike many previous laboratory ice irradiation studies \citep{bernstein_racemic_2002,munoz_caro_amino_2002}, the present work did not employ harsh acid hydrolysis during sample preparation. Consequently, these amino acid–consistent molecular formulas most likely originated during ice photochemistry and/or subsequent thermal warm-up rather than during post-extraction processing.

Based on the initial ice composition alone, the \ce{NH3}-rich initial ice composition makes pathway III particularly plausible because amine radicals (\ce{NH2}$\cdot$) form readily through a single dissociation of \ce{NH3}, whereas nitriles require multiple dissociation and radical reaction steps. Still, we cannot {\it a priori} exclude contributions from pathways I or II because we detect HMT derivatives, which form through polymerization of methyleneimine (\ce{CH2NH}) and could act as a precursor of HCN \citep{Vinogradoff_2012,Carrascosa_2021}.
 
The observed molecular inventory provides additional support for pathway III. While aminonitriles may form in irradiated ices and serve as hydrolysable precursors to amino acids during subsequent processing \citep{elsila_mechanisms_2007, Danger_2011b}, such mechanisms primarily involve single nitrile incorporation and may not readily account for the broader N-rich molecular inventory observed here. In particular, several detected molecular formulas correspond to highly nitrogen-functionalized amino acids, including asparagine, glutamine, lysine, histidine, and arginine. Although the present analysis cannot establish that these formulas uniquely represent those amino acids, their high nitrogen content is consistent with extensive C–N bond formation during processing of the \ce{NH3}-rich ice and is compatible with iterative NH$_2^{\bullet}$-mediated chemistry \citep{Danger_2013,meinert_n_2012}. Thus, pathway III provides a plausible explanation for the observed N-rich molecular compositions, although contributions from nitrile-mediated pathways cannot be excluded.

Most laboratory ice irradiation studies employing \ce{NH3} as the primary nitrogen source report amino acid inventories spanning \ce{C2}–\ce{C6}, including acidic, basic, and, in some cases, multiply aminated species, with several studies also reporting branched and non-$\alpha$ amino acids \citep{munoz_caro_amino_2002,Nuevo_2008,meinert_n_2012,Danger_2013,Sugahara_2019}. Experiments conducted at much lower photon-per-molecule doses ($\sim$0.04–0.2 photons molecule$^{-1}$; \citealt{munoz_caro_amino_2002,Nuevo_2008}), under \ce{CO}-rich compositions \citep{takano_amino_2003}, or under extended irradiation durations \citep{Sugahara_2019} generally yielded inventories restricted to relatively small \ce{C2}–\ce{C4} species with limited evidence for strongly basic or multiply nitrogen-functionalized compounds. In contrast, the SPACEMOUSE experiments recovered a broader nitrogen-rich inventory that includes additional basic, amide-bearing, and higher-carbon (\ce{C7}) amino acid–consistent molecular formulas, possibly reflecting the water-free \ce{CH3OH}:\ce{NH3} ice composition and higher photon-per-molecule doses explored here.

Samples returned from asteroid Bennu by OSIRIS-REx contain a chemically diverse inventory of extraterrestrial amino acids \citep{Glavin_2025,McCoy_2025}, providing a natural benchmark for comparison with the SPACEMOUSE residues. Elevated $^{15}$N isotopic signatures measured in several Bennu amino acids suggest partial inheritance from low-temperature interstellar or protostellar precursors \citep{Glavin_2025}. Eleven proteinogenic amino acid–consistent molecular formulas identified in the SPACEMOUSE residues overlap with those reported for Bennu \citep{Glavin_2025,McCoy_2025}. However, differences are evident. The SPACEMOUSE residues contain molecular formulas consistent with several strongly nitrogen-functionalized amino acids, including the basic amino acids lysine, arginine, and histidine, together with glutamine, that have not been reported in Bennu \citep{Glavin_2025,McCoy_2025}. The differences relative to Bennu could reflect variations in the initial ice composition or processing conditions, including lower NH$_3$ abundances during formation and/or subsequent modification of inherited precursors during parent-body processing.

Glycine's ubiquity across both previous ice irradiation experiments \citep{munoz_caro_amino_2002,Nuevo_2008,meinert_n_2012} and Bennu's amino acid inventory \citep{Glavin_2025,McCoy_2025} makes it a poor discriminator of formation environment, since simple, single-step routes to glycine are readily accessible under a wide range of conditions, including aqueous Strecker-type chemistry. Furthermore, because glycine exhibits a comparatively poor response in ESI(+) mode \citep{Hermans_2017}, its signal intensity cannot be interpreted as a measure of its abundance relative to other amino acid-consistent species and may substantially underestimate its contribution to the inventory. Larger and more highly functionalized amino acid-consistent molecular formulas instead provide potentially more diagnostic constraints on formation pathways than simple species such as glycine, as their compositions require more extensive C–N bond formation than expected from simple aqueous Strecker-type chemistry alone, although they do not uniquely identify the nitrogen-incorporation mechanism.

Determining the contribution of ice photochemistry to amino acid inventories in Bennu and other primitive small bodies will require experiments varying NH$_3$ abundance, ice composition, and irradiation conditions. These experiments must also be paired with analytical methods capable of uniquely identifying amino acids relative to their structural isomers and quantifying their abundances, as this will help constrain formation pathways. Finally, high-resolution, high-sensitivity isotopic measurements, including compound- and position-specific fractionation patterns and multiply substituted (clumped) isotopologues that constrain formation temperature and mechanism beyond bulk isotope ratios \citep{Eiler_2007}, will be needed to distinguish primary ice photoproducts from products modified during aqueous alteration \citep{Alexander_2017} and to resolve subtle isotopic signatures imprinted by ice photochemistry.

\section{Conclusion}\label{sec:conclusion}
Complex organic molecules are efficiently formed through ice photochemistry in interstellar, protostellar, and protoplanetary disk environments. While the full scope and evolutionary trajectory of this chemistry remain incompletely constrained by remote observations alone, measurements of prebiotically relevant molecules in comets, asteroids, and meteorites suggest that it can proceed to form amino acids and other compounds linked to the origins of life. In this paper, we introduced the SPACEMOUSE experimental setup, designed and built to explore the extended chemical complexity of irradiated ice chemistry, and presented a series of \ce{CH3OH}:\ce{NH3} ice irradiation experiments. Our main findings are as follows.

\begin{enumerate}

    \item Using Orbitrap analyses of residues, approximately 45\% of the detected peaks were assigned molecular formulas on average, corresponding to 1359 unique molecular formulas when combined across S1–S3 non-FA and FA analyses. The inventory is dominated by reduced, nitrogen-rich compounds, including HMT derivatives, and isotopic labeling supports their origin from ice photochemistry.
    
    \item Intensity-weighted elemental ratios (H/C = 1.9, C/O = 5.1, N/C = 0.46) show C/O and H/C values consistent with soluble organic matter in carbonaceous meteorites and asteroid samples, but a substantially higher N/C ratio \citep{schmitt-kopplin_high_2010,Glavin_2025}. This elevated nitrogen incorporation is consistent with efficient incorporation and retention of nitrogen in the detected refractory organic material.

    \item We identify seventeen molecular formulas consistent with amino acids, including formulas corresponding to fifteen proteinogenic amino acids and additional nitrogen-rich and higher-carbon candidates whose compositions are consistent with extensive C–N bond formation during ice processing.

    \item Eleven amino acid-consistent molecular formulas in the SPACEMOUSE residues overlap with those reported in Bennu, including glycine, serine, and aspartic acid, among others \citep{Glavin_2025,McCoy_2025}.
    
\end{enumerate}

These results establish SPACEMOUSE as a versatile platform for testing COM formation under astrophysically relevant conditions. Together, the nitrogen-rich HMT-related inventory and amino acid–consistent molecular formulas support extensive radical recombination pathways in HCN-free, water-free \ce{CH3OH}:\ce{NH3} ices, with subsequent parent-body processing likely modifying any inherited products.

\section*{Data Availability}\label{sec:data_available}

All in situ TPD and ex situ Orbitrap datasets, along with the custom Python scripts used for mass calibration, molecular formula assignment, and amino acid candidate data analysis, are publicly available on Zenodo at \url{10.5281/zenodo.25025560.}.

\begin{acknowledgments}
    This work was supported by the Agouron Institute (Harvard: AI-GB30.25.2; Caltech: S664120) and by the Simons Foundation International, Ltd. (award SFI-MPS-SIAP-00017352) and the Simons Foundation (award MPS-SIAP-00686302) through the Simons Investigators in Astrophysics program. This material is based upon work supported by the National Science Foundation Graduate Research Fellowship Program under grant No. DGE-2140743. Any opinions, findings, and conclusions or recommendations expressed in this material are those of the authors and do not necessarily reflect the views of the National Science Foundation.
    
    We thank Dr. Elettra Piacentino for guidance on the scientific direction of this study; Simon Andr\'en for guidance on Orbitrap operation; Dr.\ Michelle Brann for assistance with data acquisition and instrument monitoring; Dr.\ Rafael Mart\'in Dom\'enech for early guidance on the SPACEMOUSE setup; Dr.\ Alice Booth and Elizabeth Yunerman for insightful discussions; Lawrence J.\ Maney for implementing and maintaining the automated data backup system; members of the \"{O}berg Astrochemistry Laboratory; the Prof.\ Alex Sessions Laboratory for access to wet chemistry facilities; Prof. Victoria Orphan for providing access to the anaerobic chamber in her laboratory, and Dr. Stephanie A.\ Connon for assistance with its use; and the group of Prof.\ John Eiler at Caltech for access to the Orbitrap mass spectrometer. The authors used Claude Code (Anthropic) and ChatGPT (OpenAI) to assist with analysis code development, data processing, and manuscript preparation. All analyses were verified and all scientific interpretations are the authors' own.
\end{acknowledgments}

\software{NumPy \citep{Harris_2020},
          SciPy \citep{Virtanen_2020},
          Matplotlib \citep{Hunter_2007},
          pandas \citep{Mckinney_2010}
}
\appendix

\renewcommand{\thefigure}{\Alph{section}\arabic{figure}}
\renewcommand{\thetable}{\Alph{section}\arabic{table}}

\section{Temperature Calibration via TPD Comparison}
\label{sec:appendixA_temp_calibration}
\setcounter{figure}{0}
\setcounter{table}{0}

\begin{figure}[htb!]
    \centering
    \includegraphics[width=0.45\textwidth]{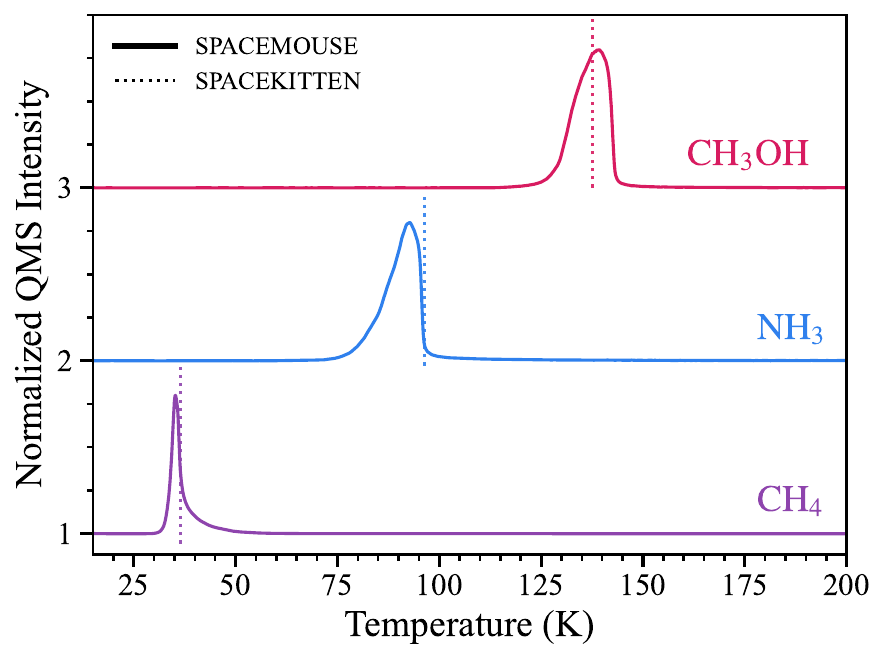}
    \caption{
    Comparison of SPACEMOUSE TPD profiles (solid lines) with SPACEKITTEN peak desorption temperatures (dotted lines) for \ce{CH4}, \ce{NH3}, and \ce{CH3OH}. Traces are independently normalized to their peak intensities to facilitate comparison of desorption temperatures.
    }
    \label{fig:temperature_comparison_mouse_kitten}
\end{figure}

To determine the accuracy of the SPACEMOUSE temperature calibration, we compared \ce{CH4}, \ce{NH3}, and \ce{CH3OH} TPD profiles with measurements from an independent setup (SPACEKITTEN). As shown in Figure~\ref{fig:temperature_comparison_mouse_kitten}, peak desorption temperatures differ by less than 5~K, supporting the accuracy of the SPACEMOUSE temperature calibration. Each experiment employed ice films of approximately 100 monolayers (ML), and traces were independently normalized to their peak intensities to facilitate comparison of desorption temperatures. Small differences in peak shape likely reflect differences in desorption kinetics, ice morphology, and coverage. The SPACEKITTEN \ce{CH3OH} data are reproduced from \citet{Narayanan_2025}, the \ce{NH3} data were provided by S. Narayanan (private communication, 2026), and the \ce{CH4} data were provided by A. McKinnon (private communication, 2026).

\section{Lamp emission and ice absorption overlap}
\label{sec:appendixB_UV_lamp_emission}
\setcounter{figure}{0}
\setcounter{table}{0}

To identify which photons contribute most effectively to ice photochemistry in this study, the vacuum-ultraviolet (VUV) emission spectrum of the \ce{H2D2} lamp used in our experiments was compared with the absorption cross sections of \ce{CH3OH} and \ce{NH3} ices. The lamp emission profile was \textit{not measured directly} in this study but was obtained from manufacturer data provided by Hamamatsu Photonics for an L11798 light source transmitted through an \ce{MgF2} window. The \ce{CH3OH} and \ce{NH3} absorption cross sections were modeled as Gaussian fits to solid-phase VUV measurements performed at 8~K by \citet{Cruz-Diaz_2014}. The cross-section curves were scaled for visual comparison with the lamp photon flux to highlight the spectral overlap that governs ice photochemistry in our experiments. 

\begin{figure}[htb!]
    \centering
    \includegraphics[width=0.5\textwidth]{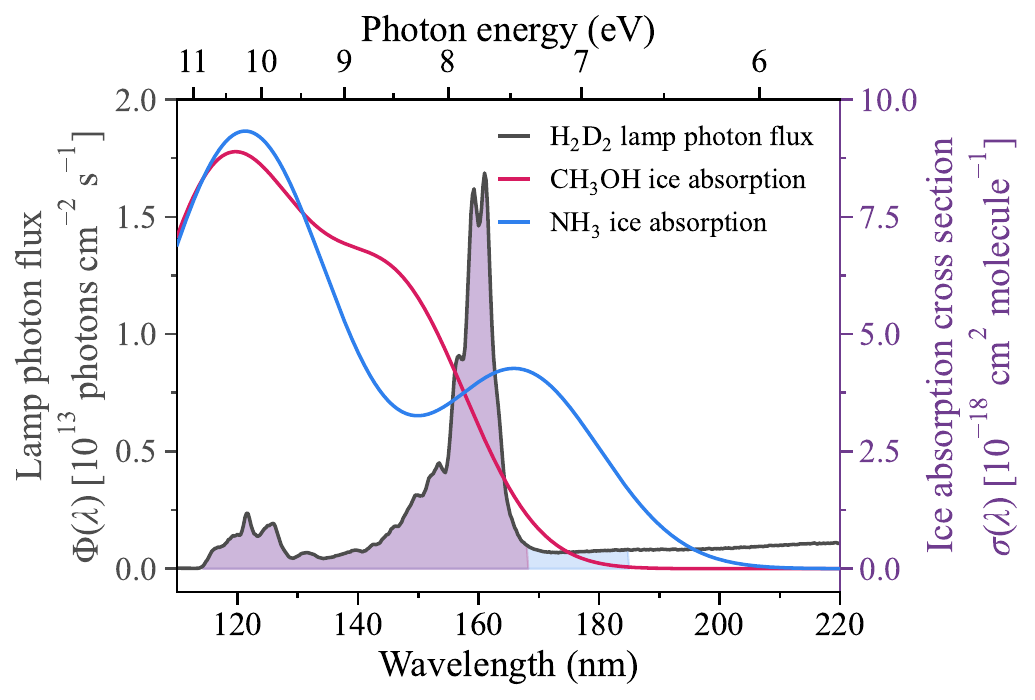}
    \caption{Comparison of the manufacturer reported VUV emission spectrum of the \ce{H2D2} lamp (Hamamatsu Photonics K.K. L11798 through a \ce{MgF2} window) with gaussian fits of \ce{CH3OH} and \ce{NH3} wavelength-dependent ice absorption cross sections, $\mathrm{\sigma(\lambda)}$ measured at 8~K \citep{Cruz-Diaz_2014}. Shaded areas indicate the wavelength regions where lamp photons overlap the photoactive bands of each ice.}
    \label{fig:lamp_flux}
\end{figure}

As shown in Figure~\ref{fig:lamp_flux}, the \ce{H2D2} lamp provides strong photon flux below 200~nm, coinciding with the principal photoactive bands of both \ce{CH3OH} and \ce{NH3}. This overlap indicates that short-wavelength photons are primarily responsible for driving molecular dissociation and subsequent photochemical processing in these ices.

\section{Orbitrap mass calibration and accuracy}
\label{sec:appendixC_Orbitrap_mass_calibration}
\setcounter{figure}{0}
\setcounter{table}{0}

In order to determine the ppm mass errors for the detected molecular formulas in the methanol–ammonia ice study, calibration curves were constructed for each Orbitrap run, under both non-FA and FA conditions. Each calibration curve was determined using up to eleven molecular formulas, as constrained by the high-intensity CHN/CHNO peaks listed in Table~\ref{tab:HMT_Analysis}. These reference formulas are well characterized in previous studies (e.g., \citealt{Danger_2013}) and include heterocycles such as HMT and its derivatives, as well as small amines and imines that are commonly observed as fragments or degradation products of larger organic species in organic residues. To ensure consistency, individual calibration curves were determined for each Orbitrap dataset analyzed in this study.

\begin{figure}[htb!]
    \centering
    \includegraphics[width=0.45\textwidth]{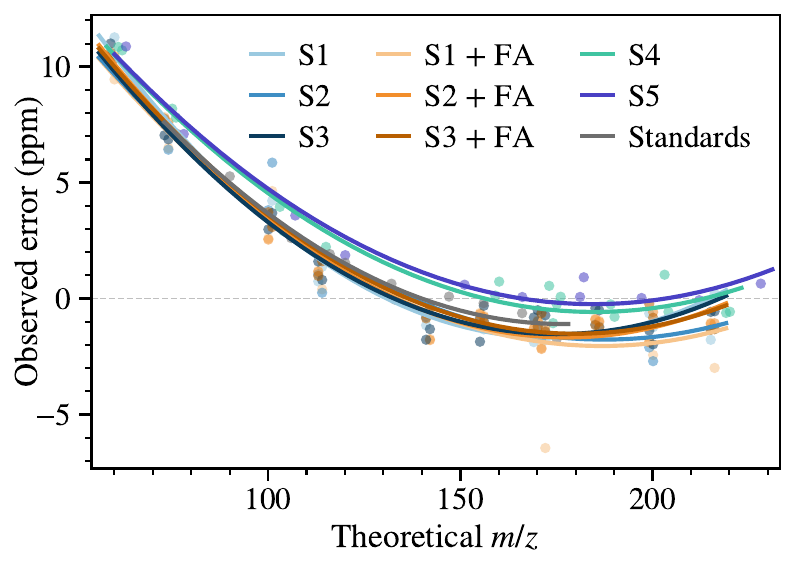}
    \caption{Quadratic calibration curves were generated by identifying consistent peaks across residues S1—5. A separate calibration using 12 amino acid standards was included as a reference to validate the mass accuracy.}
    \label{fig:calibration_curves}
\end{figure}

For samples S1--S5, we used the naturally abundant M+1 isotopologue (containing one $\mathrm{^{13}C}$ atom), and the observed ppm shifts relative to theoretical masses to determine the calibration relationships. In addition, twelve amino acid standards (L-Alanine, L-Arginine, L-Asparagine, L-Aspartic Acid, Glycine, L-Glutamine, L-Histidine, L-Leucine, L-Phenylalanine, L-Proline, L-Serine, and L-Threonine; Sigma Aldrich) were measured in September 2025 to assess instrument stability over time. The amino acid standard calibration curve exhibited only minimal mass drift, confirming that the instrument’s mass accuracy remained stable to within a few ppm over the period spanned by these measurements. All calibration curves for experiments are shown in Figure~\ref{fig:calibration_curves}.
For subsequent analysis, each mass spectrometric data set was calibrated using the respective quadratic fits shown in Table~\ref{tab:calibration_fits}.

\begin{deluxetable}{lcccc}
\tablecolumns{5}
\tablecaption{Quadratic calibration fit coefficients for all datasets.
Fits follow $\mathrm{ppm}(m) = a\,m^{2} + b\,m + c$.
Reported $R^{2}$ values correspond to the fits shown in Figure~\ref{fig:calibration_curves}.}
\label{tab:calibration_fits}
\tablehead{
\colhead{\bf Dataset} &
\colhead{\bf $a$ ($\times 10^{-4}$)} &
\colhead{\bf $b$} &
\colhead{\bf $c$} &
\colhead{\bf $R^{2}$}
}

\startdata
S1                         & 9.54 & $-0.330$ & 26.85 & 0.98 \\
S1 + FA           & 7.26 & $-0.271$ & 23.27 & 0.91 \\
S2                         & 7.05 & $-0.264$ & 23.01 & 0.95 \\
S2 + FA           & 8.53 & $-0.303$ & 25.24 & 0.98 \\
S3                         & 8.56 & $-0.300$ & 24.72 & 0.96 \\
S3 + FA           & 8.00 & $-0.288$ & 24.42 & 0.98 \\
S4                         & 7.11 & $-0.263$ & 23.73 & 0.97 \\
S5                         & 6.94 & $-0.256$ & 23.43 & 0.97 \\
Amino Acid Standards       & 8.07 & $-0.286$ & 24.17 & 0.98 \\
\enddata
\vspace{-5cm}
\end{deluxetable}


\section{Orbitrap molecular formula assignment}
\label{sec:appendixD_Orbitrap_formula_assignment}
\setcounter{figure}{0}
\setcounter{table}{0}

Molecular formulas were assigned by enumerating all plausible CHNO combinations within $\pm 5$~ppm of each calibrated peak. Elemental compositions were restricted to C, H, N, and O with $C \ge N$ and $C \ge O$. Chemical plausibility filters were then applied to exclude compositions inconsistent with known CHNO chemistry. We required $0.5 \le \mathrm{H/C} \le 3.0$, $\mathrm{O/C} \le 1$, and constrained the nitrogen-to-carbon ratio to $\mathrm{N/C} \le 1$ for small backbones ($\mathrm{C \le 5}$) and $\mathrm{N/C} \le 0.85$ for larger ones ($\mathrm{C > 5}$). These element-ratio limits encompass the distributions of soluble CHNO organics measured in meteorites and returned asteroid samples \citep{Glavin_2025}. They also fall within the 99.7\%  “common range’’ of known molecular formulas compiled by \citet{Kind_2007}, defined as the central distribution encompassing ~45,000 empirically observed small-molecule formulas from the Wiley mass spectral database, with typical bounds of $0.2 \le \mathrm{H/C} \le 3.1$, $\mathrm{C/O} \le 0.83$, and $\mathrm{N/C} \le 1$. The tiered N/C thresholds were chosen to allow nitrogen-rich HMT precursors such as 1,3,5-triazinane (\ce{C3H9N3}), identified as a key intermediate in the solid-state formation pathway of HMT under interstellar ice conditions \citealt{Vinogradoff_2012}. These thresholds also accommodate amino-HMT derivatives (\ce{C6H13N5}) detected in carbonaceous chondrites \citep{Oba_2020}, while excluding unrealistically nitrogen-enriched CHNO compositions. Prior to molecular formula assignment, peaks were identified as local intensity maxima with intensities $\geq 1000$~cps. For each science peak, the corresponding blank spectrum was searched within $\pm3$~ppm of the calibrated peak position. Peaks were retained only when the blank intensity within this window was $<1\%$ of the science peak intensity, corresponding to a science-to-blank intensity ratio $\geq100$. The $\pm3$~ppm window used for blank comparison is distinct from the $\pm5$~ppm mass tolerance subsequently used for molecular formula assignment.

\begin{deluxetable*}{ccccclccccccl}
\tablecolumns{13}
\tablecaption{Example molecular formula assignments for peaks detected in the Orbitrap mass spectrum of the residue produced by UV irradiation of an interstellar ice analog composed of \ce{CH3OH}:\ce{NH3} at 75~K for 92~h.}
\label{tab:sci_assignments}
\tabletypesize{\small}
\tablehead{
\colhead{\shortstack[c]{Mass$_{\rm obs}$\\(m/z)}} &
\colhead{\shortstack[c]{Mass$_{\rm cal}$\\(m/z)}} &
\colhead{\shortstack[c]{Mass$_{\rm theo}$\\(m/z)}} &
\colhead{\shortstack[c]{Intensity\\(cps)}} &
\colhead{\shortstack[c]{Neutral Mass\\(Da)}} &
\colhead{\shortstack[c]{Formula\\~}} &
\colhead{\shortstack[c]{C\\~}} &
\colhead{\shortstack[c]{H\\~}} &
\colhead{\shortstack[c]{N\\~}} &
\colhead{\shortstack[c]{O\\~}} &
\colhead{\shortstack[c]{DBE\\~}} &
\colhead{\shortstack[c]{ppm\\error}} &
\colhead{\shortstack[c]{Adduct\\~}}
}
\startdata
56.0502 & 56.0496 & 56.0495 & $5.8\times10^{4}$ & 55.0422 & \ce{C3H5N} & 3 & 5 & 1 & 0 & 2 & 1.53 & H$^+$ \\
57.0453 & 57.0448 & 57.0447 & $5.2\times10^{4}$ & 56.0374 & \ce{C2H4N2} & 2 & 4 & 2 & 0 & 2 & 0.47 & H$^+$ \\
58.0658 & 58.0652 & 58.0651 & $1.2\times10^{5}$ & 57.0578 & \ce{C3H7N} & 3 & 7 & 1 & 0 & 1 & 1.28 & H$^+$ \\
59.0610 & 59.0604 & 59.0604 & $3.5\times10^{6}$ & 58.0531 & \ce{C2H6N2} & 2 & 6 & 2 & 0 & 1 & 0.99 & H$^+$ \\
60.0450 & 60.0444 & 60.0444 & $1.9\times10^{5}$ & 59.0371 & \ce{C2H5NO} & 2 & 5 & 1 & 1 & 1 & 0.68 & H$^+$ \\
69.0453 & 69.0447 & 69.0447 & $2.9\times10^{6}$ & 68.0374 & \ce{C3H4N2} & 3 & 4 & 2 & 0 & 3 & 0.19 & H$^+$ \\
70.0657 & 70.0652 & 70.0651 & $5.4\times10^{4}$ & 69.0578 & \ce{C4H7N} & 4 & 7 & 1 & 0 & 2 & 0.71 & H$^+$ \\
71.0609 & 71.0604 & 71.0604 & $3.5\times10^{5}$ & 70.0531 & \ce{C3H6N2} & 3 & 6 & 2 & 0 & 2 & 0.20 & H$^+$ \\
72.0450 & 72.0445 & 72.0444 & $1.2\times10^{5}$ & 71.0371 & \ce{C3H5NO} & 3 & 5 & 1 & 1 & 2 & 0.84 & H$^+$ \\
73.0402 & 73.0396 & 73.0396 & $1.8\times10^{3}$ & 72.0324 & \ce{C2H4N2O} & 2 & 4 & 2 & 1 & 2 & -0.12 & H$^+$ \\
73.0765 & 73.0760 & 73.0760 & $3.3\times10^{6}$ & 72.0687 & \ce{C3H8N2} & 3 & 8 & 2 & 0 & 1 & -0.35 & H$^+$ \\
\enddata
\tablecomments{
Mass${\rm obs}$ and Mass${\rm cal}$ denote the observed and calibrated $m/z$ values of [M+X]$^{+}$, where X = H$^{+}$ or Na$^{+}$. The neutral monoisotopic mass (M) was derived from the calibrated adduct mass by subtracting the corresponding adduct mass. DBE denotes double-bond equivalent. Only a subset of peaks is shown; the full formula assignment table is provided in machine-readable format.
}
\end{deluxetable*}

\begin{figure}
    \centering
    \includegraphics[width=0.45\textwidth]{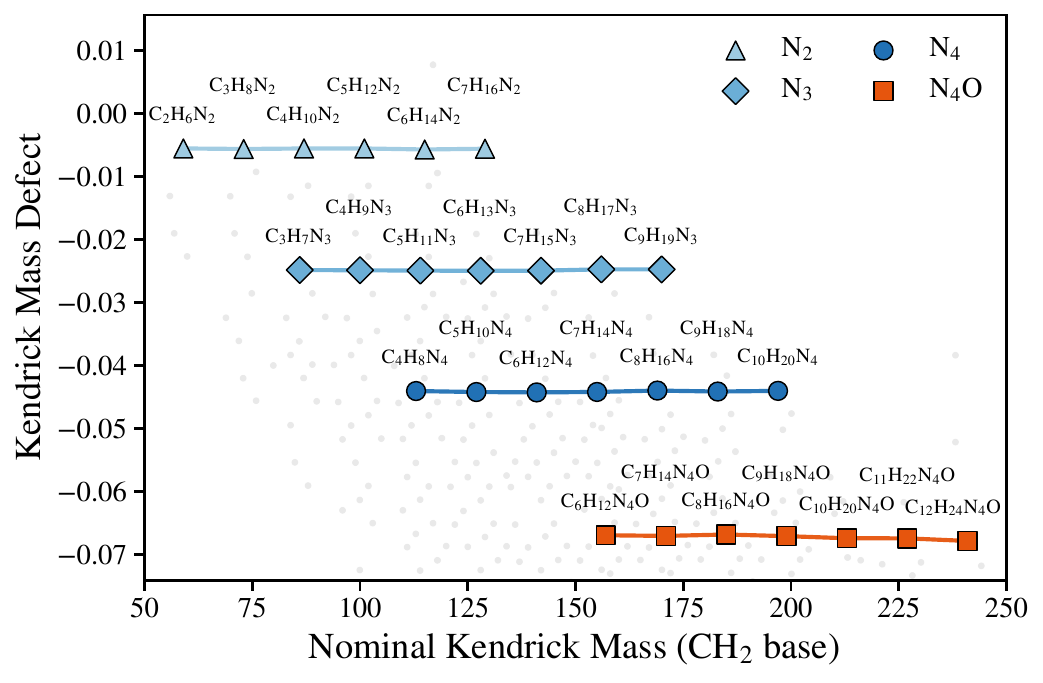}
    \caption{N-rich molecular formulas in the S3 (75~K, 92~h) residue form distinct \ce{CH2}-linked homologous series with constant N and O content and approximately constant Kendrick mass defect. Gray points show other assigned CHNO formulas.}
    \label{fig:kendrick_homologous}
\end{figure}

Double bond equivalent (DBE) values were required to be integer and non-negative, as mandated by valence and hydrogen-deficiency rules for closed-shell organic molecules \citep[Ch.~3]{Clayden_2012}, and were further restricted to $\mathrm{DBE} \le 6$ to exclude highly condensed polyaromatic structures while still allowing moderately unsaturated species such as phenylalanine. Candidates were additionally required to satisfy the neutral hydrogen-saturation limit ($\mathrm{H \le 2C + 2 + N}$) and the nitrogen rule, which requires odd nominal masses to contain an odd number of nitrogen atoms \citep{Kind_2007}. We further applied a DBE–O (double bond equivalent minus oxygen) window of $-10 \le \mathrm{DBE}-O \le 10$, following \citet{herzsprung_understanding_2014}, who showed that chemically reliable CHNO formulas cluster within a narrow DBE–O band in ultrahigh-resolution FTICR-MS data. Candidate formulas were computed for both $[\mathrm{M+H}]^{+}$ and $[\mathrm{M+Na}]^{+}$ adducts. For $[\mathrm{M+Na}]^{+}$ assignments, candidate molecular formulas were required to contain at least one oxygen atom ($O \geq 1$), providing a conservative chemical plausibility filter for sodium adduction. Among surviving candidates, the final assignment minimized $|\Delta m|$ (ppm), then favored fewer heteroatoms (N+O), lower DBE, and, if still tied, larger carbon content. Peaks with $|\Delta m| \le 5$~ppm were classified as confident detections. For the targeted amino-acid comparison, peaks within $|\Delta m| \leq 5$~ppm of an amino acid–consistent molecular formula were classified as confident detections, while peaks at $5 < |\Delta m| \leq 10$~ppm were reported as tentative detections. This tentative category was used only for the targeted amino-acid comparison and was not included in the general CHNO formula assignments. The resulting assignments were additionally examined in \ce{CH2} Kendrick mass defect space to identify homologous molecular families. As shown in Figure~\ref{fig:kendrick_homologous}, the N-rich assignments form distinct homologous series in which successive members differ by \ce{CH2} while retaining constant nitrogen and oxygen content and approximately constant Kendrick mass defect. Distinct \ce{N2}, \ce{N3}, and \ce{N4} CHN series are observed, together with an oxygen-containing \ce{N4O} series. Example molecular formula assignments illustrating the application of the assignment criteria are provided in Table~\ref{tab:sci_assignments}. 

Molecular formula assignment was intentionally conservative and restricted to CHNO compositions within the applied elemental-ratio, hydrogen-saturation, and DBE filters. This approach minimizes false positives but may exclude some chemically plausible families, particularly highly nitrogen-enriched species (e.g., polyamine-like compounds or extended HMT-derived networks) that exceed the adopted N/C constraints, and strongly oxygenated organics (e.g., polycarboxylic acids or highly oxidized polyols) that fall outside the C/O limits; the latter are expected to be minor given the low oxygen content of the bulk residue. In addition, heteroatom-bearing species outside CHNO (e.g., S-, P-, or halogen-containing compounds) were excluded by design, and features consistent with in-source fragments, cluster/multimer ions (e.g., $[\mathrm{2M+H}]^{+}$), or highly condensed polycyclic structures beyond the DBE window were removed as chemically implausible under the adopted criteria.

For the Van Krevelen comparison in Figure~\ref{fig:van_krevelen}, the
assignment above was re-run on S3 with four changes. Peaks were required to
have $\mathrm{S/N} \ge 3$, matching \citet{Danger_2021}. The DBE ceiling was
raised from 6 to 20, the DBE$-$O window was removed, and the fixed
$\pm 5$~ppm formula-assignment window was replaced by $\pm 3$~ppm. The DBE changes
are comparison analysis choices rather than criteria of \citet{Danger_2021}.
Retaining the $\pm 10$ DBE$-$O window would cap oxygen-free formulas at
$\mathrm{DBE} = 10$ and exclude 63 of the 545 formulas (11.6\%) that panel (B)
displays unfiltered. All other parameters, including the H/C and N/C limits,
are unchanged, and assignment remains CHNO-only.


\section{Qualitative TPD-QMS and Morphological Evolution}
\label{sec:appendixE_TPDs}
\setcounter{figure}{0}
\setcounter{table}{0}

\begin{figure}[htb!]
    \centering
    \includegraphics[width=0.45\textwidth]{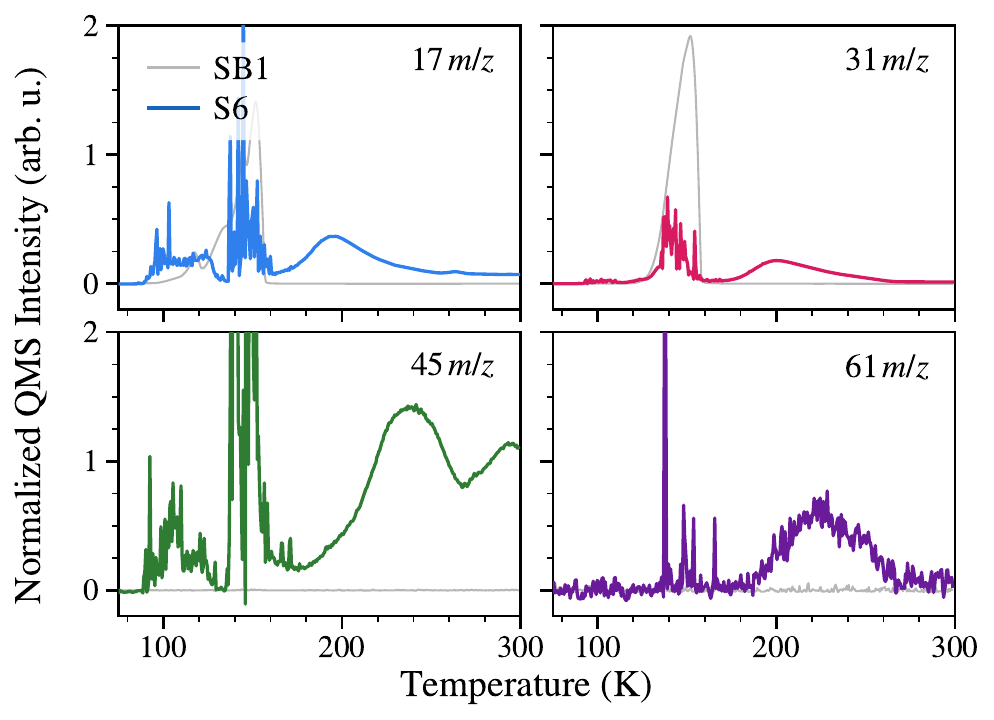}
    \caption{A comparison of TPD QMS traces 17, 31, 45, 61 $m/z$ from a non-irradiated (SB1 = Science Blank 1, 50~K, 46~h) and an irradiated sample (S6 = Science 6, 75~K, 92~h).
    }
    \label{fig:ch3oh_nh3_tpd}
\end{figure}

\begin{figure*}[t]
    \centering
    \includegraphics[width=\textwidth]{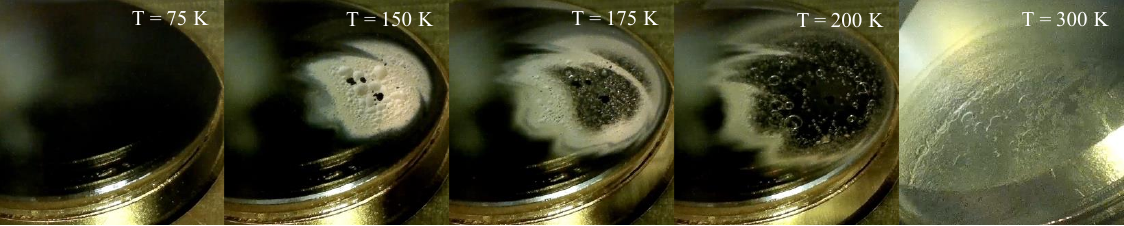}
    \caption{
    Representative optical images acquired during TPD of an irradiated ice residue (CH$_3$OH:CH$_3$$^{13}$CN). The sequence shows morphological evolution during heating, from the initially smooth ice/residue film at 75K to pore/void formation and restructuring at 150–200K, followed by the refractory residue at 300~K.
    }
    \label{fig:tpd_time_progression}
\end{figure*}

The TPDs shown in Figure~\ref{fig:ch3oh_nh3_tpd} illustrate the evolution of QMS signals at 17, 31, 45, and 61 $m/z$ for non-irradiated (SB1) and irradiated (S6) samples. These data are included to provide qualitative insight into desorption behavior, although the interpretation of individual mass channels is not unique.

In the non-irradiated sample (SB1), the $m/z = 17$ trace exhibits multiple desorption features, including a peak near $\sim$110~K consistent with NH$_3$ desorption and a broader feature extending toward $\sim$150~K. This higher-temperature feature may arise from co-desorption with CH$_3$OH or from contributions due to residual H$_2$O contamination, which is expected given the long experimental durations and is observed in control measurements. As a result, even this simple binary ice mixture demonstrates that signals at a given $m/z$ cannot be uniquely assigned to a single species.

This ambiguity carries over to the irradiated samples. While increases in signal at higher $m/z$ values (e.g., 45 and 61) are consistent with chemical evolution during irradiation, these features are not uniquely diagnostic due to fragmentation, co-desorption, and overlapping contributions from multiple species. Therefore, these data are used only to illustrate general trends rather than to assign specific molecular carriers.

The irradiated TPD spectra also exhibit sharp, transient features. Such behavior has been attributed to rapid release of trapped volatile species during restructuring of irradiated ice and organic residues. Previous studies have shown liquid-like behavior \citep{Tachibana_2017} and substantial morphological evolution during irradiation and thermal processing, including increased porosity and nanoscale restructuring of the residues \citep{Piani_2017}. The transient desorption features observed in our TPDs may similarly reflect volatile release associated with thermal restructuring of the irradiated residues during warm-up. In addition to the mass-spectrometric TPD measurements, optical images were collected during heating to track macroscopic changes in the ice/residue morphology. Figure~\ref{fig:tpd_time_progression} shows a representative time-progression series acquired during the TPD of an irradiated CH$_3$OH:CH$_3$$^{13}$CN ice sample. At 75 K, the ice film appears relatively smooth and morphologically uniform. As the temperature increases through $\sim$150–200 K, pronounced pore- and void-like structures emerge, coinciding with the primary desorption regime of volatile species. By 300 K, the volatile ice has largely desorbed, leaving behind a textured refractory residue. The observed evolution is consistent with progressive thermal reorganization of the irradiated ice/residue system during heating.


\section{Isotopic shift validation of key organic species}
\label{sec:appendixF_Orbitrap_isotopic_shifts}
\setcounter{figure}{0}
\setcounter{table}{0}

\begin{figure}[htb!]
    \centering
    \includegraphics[width=0.45\textwidth]{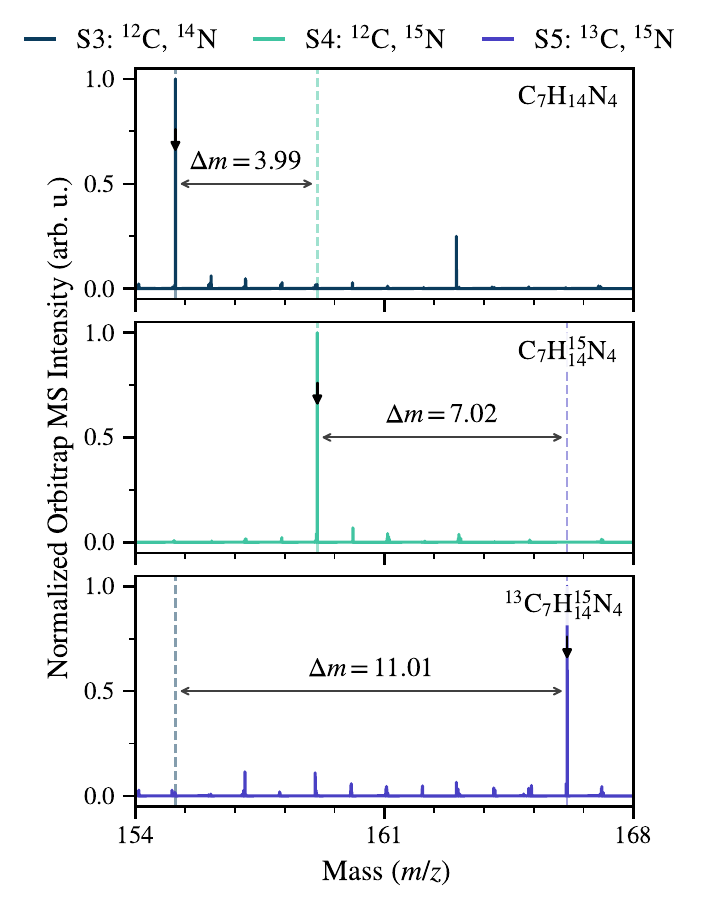}
    \caption{Calibrated Orbitrap ESI(+) mass spectra of residues S3--5 highlighting methyl-HMT (\ce{C7H14N4}) and its isotopic mass shifts following \ce{^{15}N} and \ce{^{13}C},\ce{^{15}N} substitution. Spectra are normalized to the methyl-HMT peak.}
    \label{fig:orbitrap_isotopic_shifts_HMT}
\end{figure}

\begin{figure*}[t]
    \includegraphics[width=1.0\textwidth]{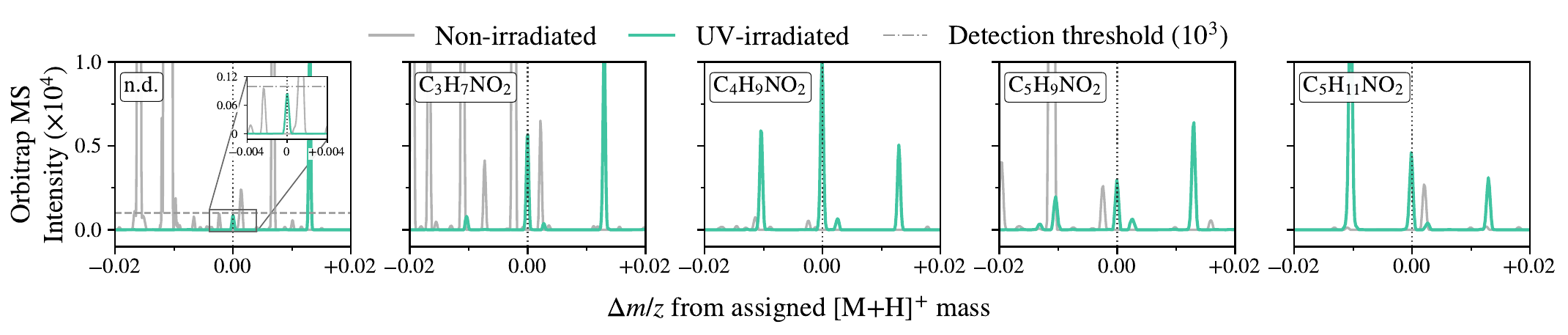}
    \caption{Calibrated Orbitrap ESI(+) mass spectra of molecular formulas consistent with glycine, alanine, aminoisobutyric acid (AIB), proline, and valine in residue S4, produced from a \ce{CH3OH}:\ce{^{15}NH3} ice irradiated for 92~h at 75~K, compared with a non-irradiated blank (SB2). Spectra are plotted as $\Delta m/z$ relative to the assigned theoretical monoisotopic [M+H]$^+$ masses of the corresponding \ce{^{15}N}-labeled formulas. Vertical dotted lines indicate the assigned masses ($\Delta m/z=0$).}
    \label{fig:amino_acids_12C15N}
\end{figure*}

Orbitrap mass spectrometry of dissolved residues S3-5 reveals methyl-HMT (\ce{C7H14N4}) and its corresponding isotopic mass shifts, as shown in Figure~\ref{fig:orbitrap_isotopic_shifts_HMT}. The peak shifts by approximately 3.99 Da in the \ce{^{15}N}-labeled residue and 11.01 Da in the \ce{^{13}C},\ce{^{15}N}-labeled residue relative to the unlabeled spectrum, consistent with incorporation of four \ce{^{15}N} atoms and seven \ce{^{13}C} atoms. These isotopic shifts provide independent confirmation of the molecular assignment of methyl-HMT.

Figure~\ref{fig:amino_acids_12C15N} shows the calibrated Orbitrap ESI(+) mass spectra of residue S4 synthesized with \ce{^{15}NH3}, highlighting molecular formulas consistent with glycine, alanine, aminoisobutyric acid (AIB), proline, and valine. Relative to the unlabeled experiment, the expected \ce{^{15}N} isotopic mass shifts are observed for alanine, AIB, proline, and valine, providing independent support for these molecular assignments. The horizontal dashed line in the glycine panel marks the adopted detection threshold of $10^3$ counts. Although the glycine signal falls below this threshold, the inset reveals a weak peak at the expected \ce{^{15}{N}}-labeled mass that is consistent with the molecular formula assignment but insufficient to confirm it.


\section{Blank experiments and Orbitrap background features}
\label{sec:appendixG_Orbitrap_blanks}
\setcounter{figure}{0}
\setcounter{table}{0}

\begin{figure}[htb!]
    \centering
    \includegraphics[width=0.45\textwidth]{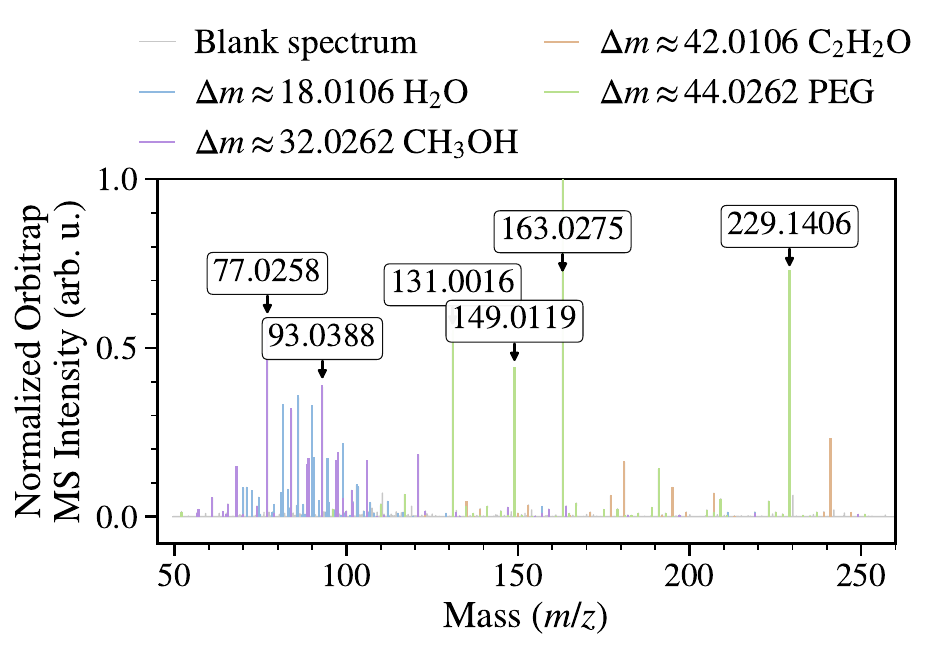}
    \caption{Orbitrap ESI(+) mass spectrum of a dissolved blank sample (SB1), highlighting dominant background peaks and recurring mass-difference series. Colored segments indicate peaks participating in common solvent- and polymer-related background patterns.}
    \label{fig:blank_orbitrap_spectra}
\end{figure}

Figure~\ref{fig:blank_orbitrap_spectra} shows the Orbitrap ESI(+) mass spectrum of a dissolved blank sample (SB1). The most intense background peaks organize into recurring mass-difference series, forming ladder-like patterns across the $m/z = 50$--300 range. Repeating spacings of $\Delta m \approx 18.01$, 32.03, 42.01, 44.03, 58.04, and 60.02~Da are observed, consistent with solvent-associated clustering, oxygenated carbonyl fragments, and polymer- or plasticizer-derived background species commonly reported in ESI(+) Orbitrap analyses. Water- and methanol-related clusters dominate the lower $m/z$ region, while higher-mass background features extend across a broader range with decreasing density. These structured patterns are characteristic of laboratory and instrumental background contamination rather than products formed during ice irradiation or warm-up.

Based on this analysis, dominant background features and low-intensity peaks were excluded from downstream molecular formula assignment. Individual background peaks were not uniquely assigned, as they form part of recurring mass-difference series characteristic of laboratory contamination. Any residue feature coincident with a blank peak within the applied mass tolerance was excluded from subsequent analysis. In addition, peaks with NL $\leq$ 1000 were removed to reduce contributions from low-intensity background signals.

\section{Amino acid detection panels and classification}
\label{sec:appendixH_Orbitrap_AA_panel}
\setcounter{figure}{0}
\setcounter{table}{0}

\begin{figure*}[htb!]
    \centering
    \includegraphics[width=0.95\textwidth]
    {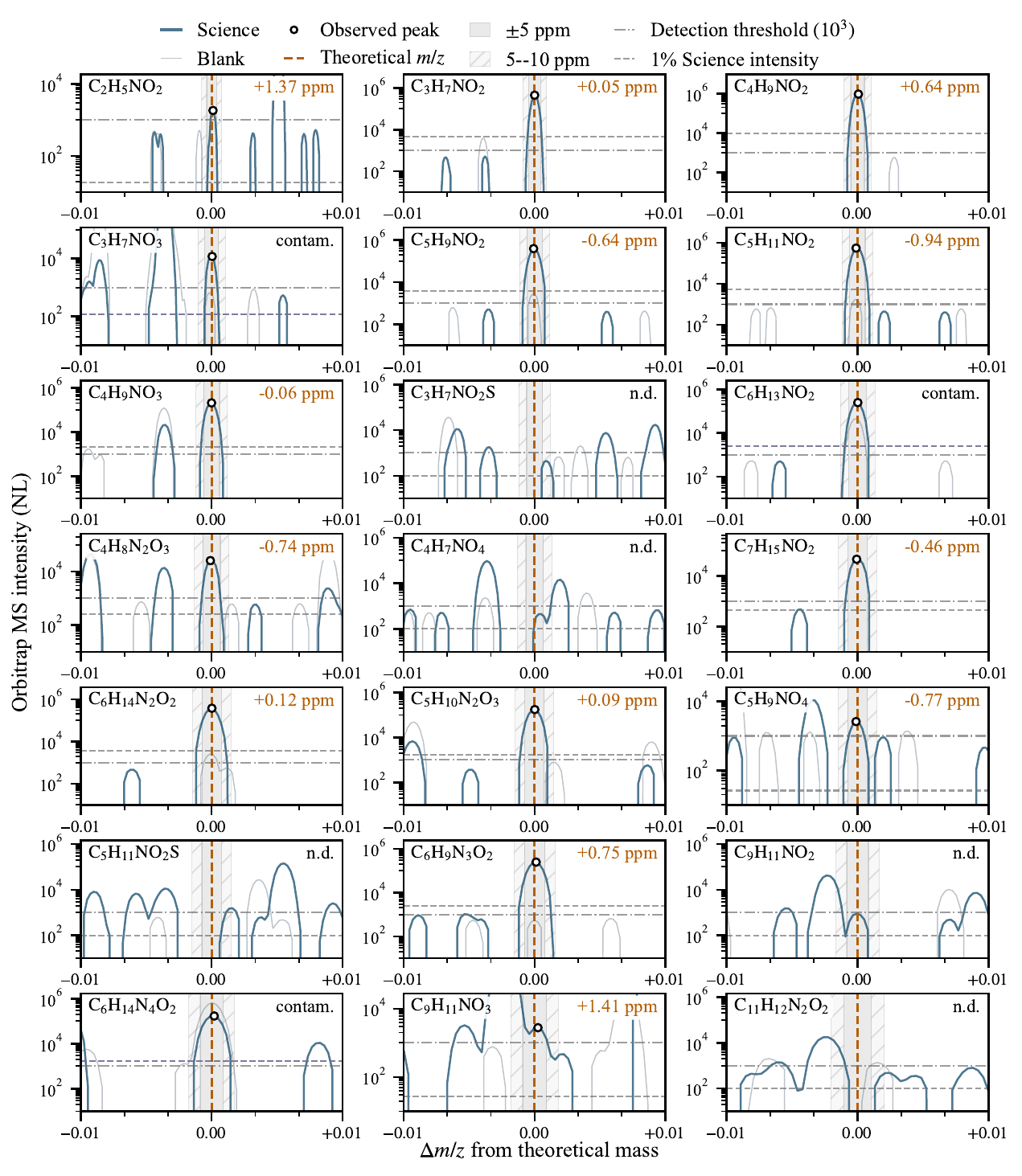}
    \caption{Calibrated Orbitrap ESI$+$ mass spectra of the S3 residue produced from UV irradiation of \ce{CH3OH}:\ce{NH3} ice at 75K for 92h, compared with a non-irradiated blank (SB1). Each panel shows one amino acid–consistent molecular formula with the theoretical mass (orange dashed line), the $\pm5$ppm formula-assignment window (gray), the adjacent 5–10ppm region (hatched), and the detection thresholds (gray dashed lines). Annotated ppm values give the calibrated mass error; \textit{contam.} indicates a blank peak within $\pm3$~ppm with an intensity $\geq1\%$ of the science peak intensity, and \textit{n.d.} indicates no detection.}
    \label{fig:orbitrap_AA}
\end{figure*}

Figure~\ref{fig:orbitrap_AA} presents the calibrated Orbitrap spectra of the non-FA S3 residue ($\mathrm{^{12}C^{14}N}$), illustrating the 21 amino acid candidates evaluated using the detection criteria defined in Appendix~\ref{sec:appendixD_Orbitrap_formula_assignment}. The figure summarizes which peaks meet these criteria, are affected by nearby contamination, or are not detected, consistent with the classifications listed in Tables~\ref{tab:AminoAcid_Detections_clean} and~\ref{tab:AA_isoshifts_clean}.

\clearpage
\bibliography{02_SM_bib}
\bibliographystyle{aasjournalv7}
\end{document}